\documentclass[11pt,a4paper]{article}
\usepackage[left=22mm,right=22mm,top=21mm,bottom=22mm,footskip=12mm]{geometry}
\usepackage{amsmath,amssymb,mathptmx,graphicx,booktabs,array,tabularx}
\usepackage[round,authoryear]{natbib}
\usepackage{caption,titlesec,placeins,url}
\usepackage[hidelinks]{hyperref}
\graphicspath{{figures/}}
\newcolumntype{Y}{>{\raggedright\arraybackslash}X}
\titleformat{\section}{\large\bfseries}{\thesection.}{.5em}{}
\titleformat{\subsection}{\normalsize\bfseries}{\thesubsection}{.6em}{}
\titlespacing*{\section}{0pt}{9pt plus 2pt minus 2pt}{3pt}
\titlespacing*{\subsection}{0pt}{7pt plus 1pt minus 2pt}{2pt}
\newcommand{\VOHI}{\mathrm{VOHI}}
\newcommand{\plotfig}[4]{\begin{figure}[!htbp]\centering
\includegraphics[width=#1\linewidth,keepaspectratio]{#2}
\caption{#3}\label{fig:#4}\end{figure}}
\newcommand{\lead}[1]{\par\smallskip\noindent\textbf{#1.}\enspace}
\makeatletter
\renewcommand{\maketitle}{\begingroup\centering
{\fontsize{19}{21}\selectfont\bfseries\@title\par}\vspace{6pt}
{\large\@author\par}\endgroup}
\makeatother
\title{Improving Observability of Merchant Vessel Daily Operational Reports using Physics-informed methods and sequential Bayesian estimation}
\author{Shailesh S. Jha$^{1,\dagger}$, Atul Agarwal$^2$, H. S. Samant$^3$, and D. Upadhyay$^{4,*}$}
\date{}

\begin{document}
\setlength{\abovedisplayskip}{5pt plus 1pt minus 2pt}
\setlength{\belowdisplayskip}{5pt plus 1pt minus 2pt}
\setlength{\abovedisplayshortskip}{2pt}
\setlength{\belowdisplayshortskip}{4pt}
\setlength{\jot}{2pt}
\maketitle
\smallskip
{\small\noindent $^1$ Former VP Technical, 5 Stars Shipping ($\dagger$ deceased).\\
$^2$ Fleet Director, Bernhard Schulte Ship Management (atul3515@hotmail.com).\\
$^3$ Director, ideawharf.inc (samant01@gmail.com).\\
$^4$ CTO, Saab Inc. \quad $^*$ Corresponding author, D. Upadhyay (deveshu@gmail.com).\par}

\section*{Abstract}

Routine daily vessel reports provide a sparse but
longitudinal record of propulsion, fuel consumption,
loading and environmental conditions. A fundamental
question is whether successive daily observations
provide sufficient information to assess vessel
condition and distinguish the underlying mechanisms
of performance degradation.

This paper develops a physics-informed framework
combining propulsion kinematics, energy balance,
loading-conditioned statistical models and sequential
Bayesian estimation. A structural observability
analysis establishes the combinations of hull resistance,
propulsive efficiency and engine conversion losses
that can be inferred from available measurements,
and identifies the additional information required
for their independent estimation.

The framework is evaluated using 2,833 daily reports
from a Capesize bulk carrier spanning January 2011
to August 2020, of which 2,164 satisfy the sailing and data-quality
criteria. At comparable rotational speed, laden
operation exhibits a 0.99-knot speed deficit and
a 7.75-percentage-point increase in corrected slip.
Comparing the final two 12-month periods, the partially
pooled model gives an increase in mean laden fuel
deviation at comparable water speed of 4.02 tonnes per
day. The median increase is 1.87 tonnes per day.
Excluding the last quarter of 2019 reduces the mean
increase to 1.15 tonnes per day.

Sequential Bayesian assimilation reduces conditional
uncertainty in the combined hydrodynamic loss.
The inferred engine loss depends on how indicated
load represents power. Recent same-mode persistence
outperforms the Bayesian estimator in all four daily
forecast comparisons.

The findings demonstrate that physics-informed
analysis can extract additional diagnostic value
from sparse operational reports, quantify the limits
of physical observability and guide the selection
of instrumentation required for improved vessel
health assessment and prognostics.

\smallskip\noindent\textbf{Keywords}\quad ship performance monitoring, propeller slip, bulk carrier, ballast and laden operation, Bayesian estimation, condition monitoring

\section{Introduction}
Ocean-going merchant vessels routinely transmit operational reports to shore-based engineering supervisors. These reports contain signals that are individually coarse, but their repeated observation across years, routes and loading conditions can support a systematic assessment of vessel performance and state. Conventional inspection of speed, fuel oil (FO) and lubricating oil (LO) consumption does not necessarily distinguish a change in operating point from degradation in the hull, propulsion train or engine. The challenge is particularly pronounced when alternating between ballast and laden operation.

Fleet engineers consulted for this study \citep{sme_discussions} emphasized the value of more frequent measurements and better descriptions of the operating environment. Yet the sparse-form daily report remains a routine exchange among charterers, ship managers and owners. A practical question follows. If a vessel reports a performance deviation in the current report, how much of that change can be explained from the reported speed, loading and sea conditions and how much can be attributed to other parasitic losses and operational artifacts? 

Comparing a vessel with its own operating history follows the general approach of ISO~19030 \citep{iso19030,iso19030b}. Part~3 addresses the use of speed over ground as a proxy for water speed and alternative estimates of delivered power \citep{iso19030c}. Full-scale propulsion models have also addressed different loading conditions \citep{pedersen2009}. Here, we project current along the reported course and use indicated load as a power proxy. The resulting statistical intervals cannot account for unknown bias in either proxy. Calibrated shaft power, independent water speed and detailed wave observations are unavailable. We therefore assess relative operational performance without claiming conformity with ISO~19030.

Previous studies have examined uncertainty in noon reports \citep{aldous2013}, combined physical and statistical models for trim optimisation from these reports \citep{zwart2023}, and used a Bayesian model with measured shaft power to assess biofouling \citep{bakka2023}. Here we ask which losses remain distinguishable when the shore engineer has only the daily report, and whether the information added by successive reports improves prediction.

Table~\ref{tab:channels} identifies the quantities available to the shore engineer. Some fields describe the same physical observation twice. A speed calculated from distance and hours, for example, cannot provide an independent check on those inputs. The same issue arises when interpreting slip.
\begin{table}[!htbp]\centering\small
\caption{Daily report channels and their roles in the analysis. Engine oil records retain their original reporting intervals.}\label{tab:channels}
\begin{tabularx}{\linewidth}{@{}l >{\raggedright\arraybackslash}p{.34\linewidth} Y@{}}\toprule
Columns & Reported quantity & Interpretation and units\\\midrule
A--D & Date, position and port & Chronology, route and boundaries between voyages\\
E--G & Distance, sailing hours and speed & Nautical miles (nmi), hours (h) and speed over ground (kn)\\
H--K & Slip, pitch, engine speed and load & Fraction, metres, revolutions per minute (RPM) and indicated load $L$ (\%)\\
L--Q & Course, Beaufort force, wind and current speeds and directions & Bearings in degrees, wind in m/s and current in kn. Direction conventions require verification.\\
R--T & Forward and aft draft, performance speed & Draft and trim (m). Performance speed (kn) supplies no independent water-speed check.\\
U--V & Fuel oil and diesel oil & FO assumed in t/24\,h. Diesel oil is unreported and excluded.\\
W & Main engine (ME) cylinder LO & Litres per 24\,h during ME operation\\
X & ME crankcase LO & Litres over the preceding continuous ME operating period\\
Y & Auxiliary engine (AE) crankcase LO & Litres per 24\,h at sea and in port\\\bottomrule
\end{tabularx}\end{table}

Daily operational reports typically comprise temporally
aggregated measurements, expressed as averages or
accumulated quantities over the reporting interval.
Consequently, the chronological concatenation of these
reports constitutes a time series of summary statistics.
Such temporal aggregation inherently limits the
information content of the dataset, obscuring intra-day
variability, transient operating conditions and
short-timescale dynamics.

Beyond these limitations in temporal resolution,
a fundamental challenge in vessel performance
monitoring is that the physical mechanisms responsible
for performance deterioration are only indirectly
observed through routine operational measurements.

\textit{Increasing the length of the historical record
can improve the statistical characterization of
long-term performance trends but cannot, by itself,
recover information lost through temporal aggregation.}
A fundamental challenge in vessel performance
monitoring is that the physical mechanisms responsible
for performance deterioration are only indirectly
observed through routine operational measurements.
An increase in fuel consumption, for example, may
result from increased hull resistance, reduced
propulsive efficiency, deterioration in engine
conversion efficiency, or a combination of these
mechanisms. Similar ambiguity exists in interpreting
changes in vessel speed, engine loading and
propeller slip.

Consequently, the availability of a large historical
dataset does not necessarily guarantee complete
observability of the underlying vessel condition.
The information content of the measurements,
their physical dependencies and their sensitivity
to individual degradation mechanisms determine
the extent to which these mechanisms can be
independently estimated.

Physics-informed modeling provides a systematic
means of exploiting the relationships between
available measurements, reducing diagnostic
ambiguity and establishing the limits of inference.
Furthermore, treating each daily report as an
incremental observation of an evolving physical
system enables sequential refinement of vessel
condition estimates and their associated
uncertainties. We first establish which reports can be compared and which losses the measurements can distinguish. We then test the method on later voyages, comparing predictions with actual reports before updating the state estimate. Finally, two historical alerts illustrate what a fleet manager could investigate. Appendix~\ref{app:lo} treats lubrication separately.
\subsection{Principal contributions}
\label{sec:contributions}

The principal contributions of this paper are
summarised as follows.

\begin{enumerate}

\item \textbf{Physics-informed observability analysis.}
A mathematical formulation relating hull resistance,
propulsive efficiency and engine conversion efficiency
to observable vessel performance quantities is
developed. The formulation establishes the structural
limitations of conventional operational measurements
and the conditions required for independent estimation
of degradation mechanisms.

\item \textbf{Loading-conditioned performance assessment.}
A hierarchical modelling framework is developed
to account for differences in vessel displacement,
draft, trim and propulsion characteristics between
ballast and laden operation, while exploiting shared
information across operating conditions.

\item \textbf{Incremental Bayesian condition estimation.}
A sequential estimation framework assimilates
successive daily reports to update the inferred
vessel condition and quantify uncertainty in
observable degradation states.

\item \textbf{Longitudinal performance assessment.}
A decade of operational data is examined to
characterise the progressive evolution of vessel
performance, distinguish loading-dependent trends
and investigate the diagnostic implications of
divergent performance indicators.

\item \textbf{Operational decision support.}
A reproducible framework is developed for evaluating
incoming daily reports against established historical
references, identifying persistent performance
departures and supporting fleet engineering
investigations.

\item \textbf{Measurement requirements for improved
diagnostics.}
The observability formulation provides a systematic
basis for identifying additional measurements
and reporting channels that can improve physical
state estimation, diagnostic discrimination and
prognostic capability.

\end{enumerate}
\section{Dataset and methods}\label{sec:method}
\subsection{Report quality and operating conditions}
The dataset contains 2,833 reports from January 2011 to August 2020. A truncated date was assigned a year only when the adjacent complete dates admitted a unique solution. All 438 truncated dates met this condition and the resulting sequence was chronological. The full record preserves 192 main-engine operating segments for voyage accounting. Of 2,424 reports with positive sailing hours, RPM and speed, 2,164 met the sailing and data-quality screen across 184 sailing legs.

We retained reports with 18--26 sailing hours, 40--110 RPM, speed of 3--20 kn, indicated load of 1--100\%, FO of 1--100 t/24\,h and both drafts between 3 and 20 m. Applied in this order, the limits excluded 231, 0, 0, 14, 15 and 0 reports, respectively. The lower duration limit retains days with at least three quarters of a nominal day under way. Waiting, manoeuvring or a faster run to make up time can still affect a daily average. We repeat the matching with 22--26 h. These screening ranges describe the analysis population. They do not prescribe equipment operating limits.

Of the 260 excluded sailing reports, 57 (21.9\%) exceeded Beaufort force 5, compared with 643 of 2,164 (29.7\%) retained. Median engine speeds were 73.2 and 74.0 RPM, respectively. Only one excluded and eleven retained reports showed speeds below 8 kn. These comparisons give little indication of preferential exclusion of heavy weather or slow passages. The record contains no verified fault labels with which to test exclusion of machinery failures.

The qualified record covers 632,020 nmi and 51,574 reported hours. The source heading \emph{24h Cons} suggests a daily FO rate. Within each loading mode we centred fuel and hours in 1 RPM bands with at least ten reports and variable durations. Correlations were 0.13 in ballast ($n=867$) and 0.07 when laden ($n=1,232$). Each extra hour corresponded to 0.26 and 0.19 additional reported units, respectively, well below the roughly 1.8 t per hour expected for interval totals at typical consumption. This supports the daily convention without establishing uniform reporting. Multiplying each rate by the fraction of a day sailed gives an estimated 94,887 t. Treating all entries as interval totals would give 95,523 t.

Let $D_f$ and $D_a$ be forward and aft draft. Mean draft $D=(D_f+D_a)/2$ and trim $T_r=D_a-D_f$ describe immersion. We infer ballast for $D\leq11$ m (895 reports) and laden operation for $D\geq13$ m (1,266). Three intermediate reports remain unclassified. No cargo manifest is available to verify the inferred modes.

The two groups average 8.59 and 16.79 m draft. The 5th and 95th percentiles of engine speed are 72 and 83 RPM. These service values and the reported pitch provide vessel context. Verified deadweight, design and scantling drafts, maximum continuous rating and rated RPM were unavailable.
\subsection{Statistical characteristics of the operational dataset}
\label{app:statistics}

\subsubsection{Marginal distributions}

Figure~\ref{fig:distributions} presents the marginal
distributions of the principal operational variables across
the 2,164 qualified sailing reports. Section~\ref{sec:kin} defines the kinematic quantities used in both figures. The concentration
of engine RPM, indicated load and fuel consumption reveals
preferred operating regimes. The distinct low- and
high-draft populations provide empirical justification for
separating ballast and laden operation. The asymmetric trim
distribution further illustrates differences in vessel
loading and submerged geometry.

\plotfig{.95}{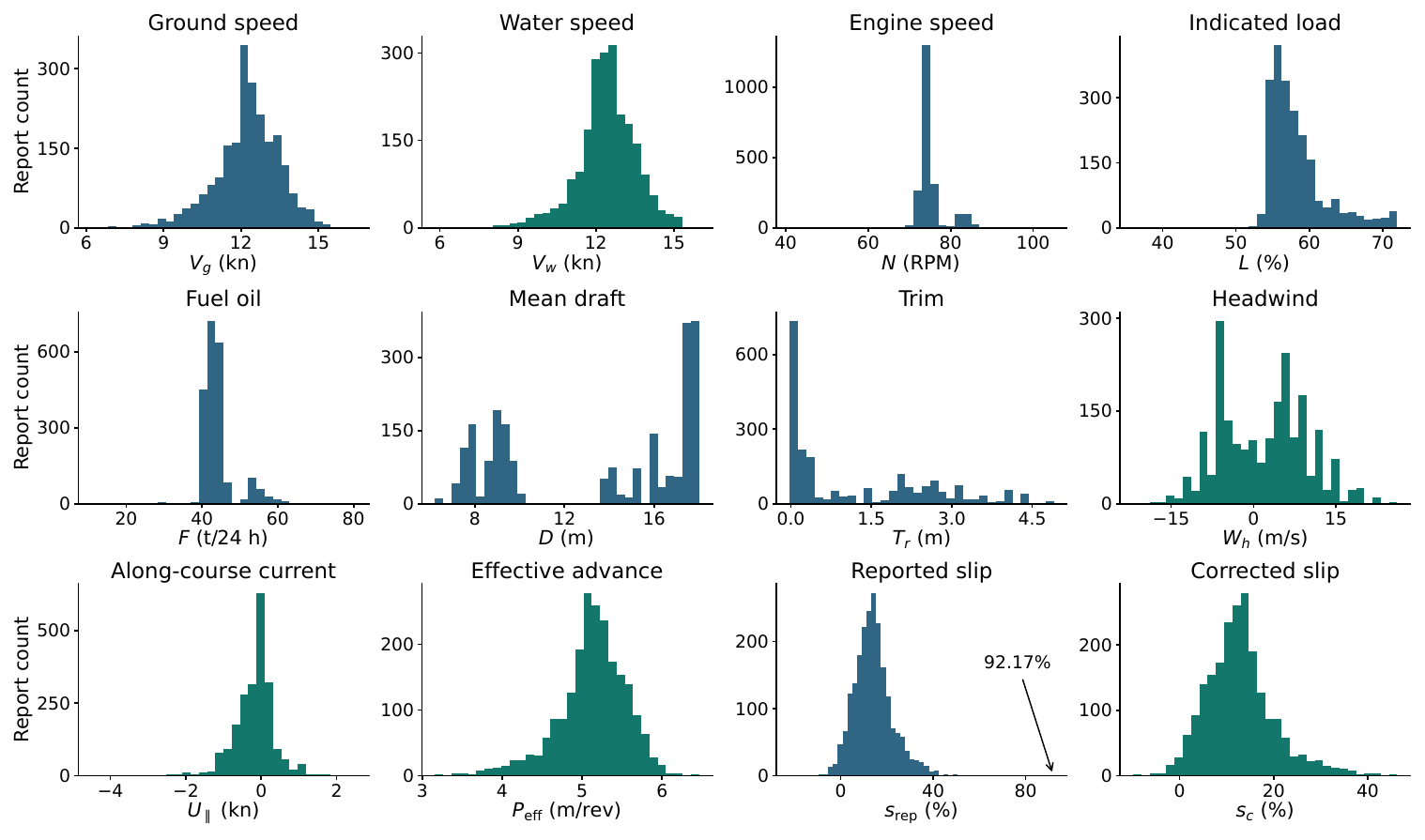}{Distributions of the qualified reports. Each panel uses 2,164 reports except corrected slip ($n=2,162$). Reported slip retains the two inconsistent entries, including 92.17\%. Water speed, wind and current components, effective advance and corrected slip are reconstructed. Mean draft and trim use both reported drafts.}{distributions}

The distributions of headwind and longitudinal current
illustrate the variability of environmental exposure.
Estimated speed through water (STW) and effective advance are derived quantities
whose distributions reflect both vessel operation and
environmental corrections. Negative apparent slip may
occur under favorable currents. Collectively, these
distributions motivate the operating-envelope restrictions
introduced in Section~\ref{sec:operating_envelope}.

\subsubsection{Correlation and measurement dependencies}

Figure~\ref{fig:correlation} presents the Spearman rank
correlation matrix of the operational variables. Spearman
correlation characterises monotonic associations without
requiring an underlying linear relationship.

\plotfig{.82}{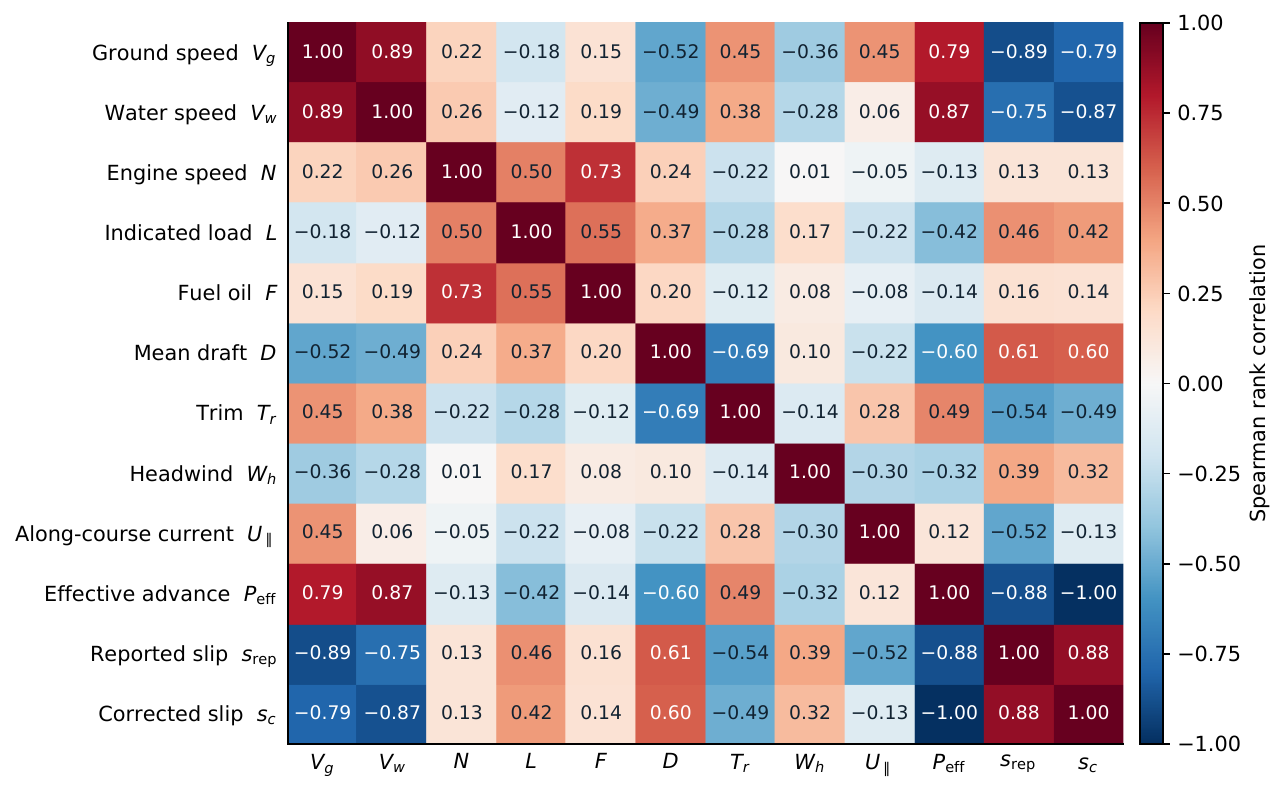}{Spearman rank correlations for the variables in Figure~\ref{fig:distributions}. Pairs involving corrected slip use 2,162 reports. All other pairs use 2,164. Shared inputs introduce mathematical dependencies.}{correlation}

Engine RPM and fuel consumption exhibit a positive
correlation of approximately $0.73$, consistent with
increasing propulsion power demand at higher rotational
speeds. Estimated STW and corrected slip exhibit a strong
negative correlation of approximately $-0.87$. This
relationship is partly algebraic, as evident from
Equation~\eqref{eq:slip}.

These dependencies have two important implications.
First, incorporating both speed deficit and slip deviation
as independent contributions to the operational health
index would introduce redundant information. Second,
strong statistical correlations alone cannot establish
independent physical observability of hull resistance,
propulsive efficiency and engine conversion losses.

The correlation matrix therefore provides additional
motivation for the observability analysis in
Section~\ref{sec:ident}. The Bayesian estimator uses
the covariance of condition-normalized reference
residuals, which differs from the marginal correlation
matrix presented here.

\section{Environmental and propulsion kinematics}\label{sec:kin}
A following current can increase the distance travelled in a day without any change in propeller speed. The same current then makes apparent slip fall. We reconstruct both quantities before fitting reference models so that a change in the operating environment is less likely to be mistaken for a change in vessel condition.

Let $V_g$ denote speed over ground (SOG) and $U_c$ current speed, both in knots. The dataset supplies course $\theta_s$, current direction $\theta_c$ and wind direction $\theta_w$ in degrees. Converting bearings to radians and assuming current flows towards its bearing and wind blows from its bearing gives
\begin{align}
 U_\parallel &= U_c\cos(\theta_c-\theta_s), & V_w &= V_g-U_\parallel,\label{eq:current}\\
 W_h &= W\cos(\theta_w-\theta_s), & W_x &= W\sin(\theta_w-\theta_s).\label{eq:wind}
\end{align}
A positive along-course current $U_\parallel$ assists motion. The estimated speed through water (STW), $V_w$, uses only the along-course correction. Wind speed $W$ gives a headwind component $W_h$ and a signed transverse component $W_x$, all in m/s. Neither leeway nor within-day changes in direction can be recovered from these averages.

At engine speed $N$ in RPM, assume a 1:1 shaft ratio so that shaft frequency $n=N/60$ is in revolutions per second. The nominal pitch is $P_0=5.887$ m per revolution and $k=0.514444$ m/s per knot. For reported slip fraction $s_{\rm rep}$, reconstructed apparent slip, $s_a$, and corrected slip, $s_c$, are
\begin{equation}
 s_a=1-\frac{kV_g}{nP_0},\qquad
 s_c=s_{\rm rep}+\frac{kU_\parallel}{nP_0}.\label{eq:slip}
\end{equation}
Slip is retained for positive pitch and $|s_a-s_{\rm rep}|\leq0.005$, equivalent to 0.5 percentage points (pp). Thus $s_c$ approximates $1-kV_w/(nP_0)$ to the reporting tolerance. Effective advance per revolution $P_{\rm eff}=kV_w/n$ describes vessel motion. It differs from geometric pitch and from the water advance at the propeller.

The wind channel equals $0.836B^{1.5}$ m/s to numerical precision throughout the qualified dataset, where $B$ is Beaufort force. In 2,081 reports, SOG equals distance divided by duration. Accordingly, we test both current-direction conventions and repeat the analysis with $B\leq5$ and $B\leq4$. Neither restriction excludes swell.

The \emph{performance speed} field is zero in 89 reports. In all 2,075 positive entries it equals $V_g+U_\parallel$ to within $10^{-6}$ kn. This is the opposite sign to Equation~\eqref{eq:current}. The identity does not establish which input was calculated from the others. Without the original direction convention or an independent speed log, this field cannot validate either reconstruction. Unrecorded swell can raise resistance and appear as a speed deficit or a fuel excess even in light winds.

\subsection{Loading, matching and historical references}\label{sec:operating_envelope}
Loading changes wetted area, submerged geometry, wake and propeller inflow. Two comparisons serve different purposes. At comparable RPM we ask how much speed and slip differ between modes. At comparable STW we ask how much more fuel the vessel uses to sustain that speed. Neither comparison assumes hydrodynamic equivalence between ballast and laden operation.

Each laden observation is paired with the closest available ballast observation within 180 days, 3 m/s in each wind component, one Beaufort unit and 0.5 kn in along-course current. The additional tolerance is 2 RPM or 0.5 kn STW, respectively. Euclidean distance uses differences divided by their tolerances. Matches may be reused. We average differences within each represented laden leg and then give each leg equal weight.

For conditional 90\% intervals we resample the represented laden legs with replacement 5,000 times and take the 5th and 95th percentiles of the resulting means. This retains the original pairs. Reuse of a ballast report across legs can induce further dependence that these intervals omit.

For monitoring, the first 541 qualified reports, through 1 June 2013, define a fixed historical reference. The remaining 1,623 form a chronological holdout. The reference represents observed service conditions, with no assumption of a clean hull. A two-component Gaussian mixture fitted to reference-standardised RPM and indicated load $L$ describes operating regimes independently of the draft classification.

We predict STW, load and corrected slip from a feature vector $\mathbf{x}=(N,D,T_r,W_h,W_x,W,B)^\top$, where $\top$ denotes transpose. To predict daily fuel rate $F$ at speed we replace $N$ with $V_w$. To predict fuel at a given engine setting we retain $N$ and add $L$. Linear fits in $N$ and $N^3$ and histogram gradient boosting (150 iterations, 12 leaves, squared-norm penalty of 2) provide benchmarks. We fit boosted models both across modes and separately by mode. The main comparison uses quadratic models fitted jointly, separately or with partial pooling across the two loading modes.

For report $i$ with measured response $y_i$ and mode $c_i$, let $\phi_i$ contain standardised inputs, their squares and pairwise products. Write $\tilde\phi_i=(1,\phi_i^\top)^\top$. A shared intercept $b$, shared coefficients $\boldsymbol\beta$ and mode-specific deviations $\boldsymbol\delta_c$ give prediction $\hat y_i$ and penalised loss $\mathcal L$,
\begin{align}
 \hat y_i &= b+\boldsymbol\beta^\top\phi_i+\boldsymbol\delta_{c_i}^\top\tilde\phi_i,\label{eq:model}\\
 \mathcal L &=\sum_i(y_i-\hat y_i)^2+
 \alpha\left(\|\boldsymbol\beta\|_2^2+\lambda\sum_c\|\boldsymbol\delta_c\|_2^2\right).\label{eq:ridge}
\end{align}
The squared Euclidean penalties leave $b$ unpenalised. We fix $\alpha=10$ as a common regularisation scale for the standardised fits to limit variation in the small reference samples. We make no claim of optimality. For each target we order the $n_d$ distinct eligible reference dates. In a $k$-split comparison the final $k$ blocks each contain $\lfloor n_d/(k+1)\rfloor$ dates. Each block is predicted from all earlier dates, with scaling fitted on the training data. Dates stay intact, but segments may cross boundaries. There is no intervening gap.

Within each of four outer calibration splits, three inner splits select $\lambda$ from $\{0.1,1,10,100,1000\}$ by the lowest mean absolute error across validation reports. Outer errors supply the forward calibration. We repeat the three-split selection on the full reference and freeze the resulting fit.

For each target, a report has \emph{support} when its predictors fall within their mode-specific 1st--99th reference percentiles and its standardised fifth-neighbour distance is below or equal to the 95th percentile of corresponding reference distances calculated with the report itself excluded. Unsupported reports receive no score for that target. This empirical check limits extrapolation without assigning a probability of correctness.

Neighbour searches use the unexpanded predictors, centred and scaled by the reference mean and standard deviation within mode. Because $W^2=W_h^2+W_x^2$ and $W$ follows directly from $B$, the four wind coordinates give weather extra weight. We also recompute distances and their thresholds using only $W_h,W_x$ for wind, retaining all marginal bounds and the fitted models.

\subsection{Residuals and operational health}
For target $j$, define adverse deviation $e_j$ as predicted minus observed STW or observed minus predicted for the other targets. Let $m_j$ and $a_j$ denote the median and median absolute deviation of forward calibration errors for the relevant mode. The standardised deviation $z_j$ and score $H$ are
\begin{equation}
 z_j=\frac{e_j-m_j}{\max(1.4826a_j,\epsilon_j)},\qquad
 H(z)=100\exp\!\left[-(\ln 2)\frac{\max(0,z)}{3}\right].\label{eq:score}
\end{equation}
The minimum scale $\epsilon_j$ is 0.001 for slip fractions and 0.05 in the native units of speed, load or fuel. A departure of three robust scale units halves the score. With subscripts $s$ for corrected slip and $F|V_w$ for fuel at estimated water speed, the vessel operational health index is
\begin{equation}
 \VOHI=\tfrac12 H(z_s)+\tfrac12 H(z_{F|V_w}).\label{eq:vohi}
\end{equation}
At fixed RPM and pitch, speed and slip convey much the same information. Including only slip in the first term avoids rewarding or penalising the same speed change twice. Both terms must have support. A score of 100 means neither exceeds its calibration median. It cannot certify mechanical condition or distinguish further improvements.

\subsection{Power balance and observability}\label{sec:ident}
The statistical deviations describe what changed. The power balance determines how far those deviations can identify a cause. In the context of vessel performance monitoring,
\textit{observability} refers to the ability to infer
the underlying physical states of a vessel from the
available measurements over time. For example, an
increase in fuel consumption at a comparable vessel
speed may arise from increased hull resistance,
reduced propulsive efficiency, deterioration in engine
conversion efficiency, or a combination of these effects.

The ability to distinguish between these mechanisms
depends on the availability of measurements with
sufficiently distinct sensitivities to the underlying
physical states. Increasing the number of observations
can improve estimation accuracy, but cannot, by itself,
resolve structural ambiguities in the measurement model.
The following physics-based formulation establishes
the conditions under which these degradation mechanisms
can be independently inferred.

At water-relative speed $V=kV_w$ in m/s, a simplified resistance and energy balance is
\begin{align}
 R_F&=\tfrac12\rho S C_F V^2, & R_T&=R_F+R_W+R_A+R_{\rm other},\label{eq:force}\\
 P_E&=R_TV, & \dot m_f&=\frac{R_TV}{\eta_D\eta_S\eta_E H_f}.\label{eq:energy}
\end{align}
Here $\rho$ is water density, $S$ wetted area and $C_F$ the friction coefficient. Total resistance $R_T$ includes friction $R_F$, wave-making $R_W$, added environmental resistance $R_A$ and remaining resistance $R_{\rm other}$, all in newtons. Surface roughness can alter $C_F$. We therefore avoid counting the same increase again as a separate fouling force. Effective towing power $P_E$ is in watts. Fuel mass flow $\dot m_f$ is in kg/s for lower heating value $H_f$ in J/kg. The efficiencies $\eta_D$, $\eta_S$ and $\eta_E$ describe propulsion, shaft transmission and engine conversion, respectively.

Cargo affects the power required even when speed is constant. With vessel mass including cargo $m_v$, added mass $m_a$, time $t$, thrust deduction fraction $t_d$ and propeller thrust $T_p$, longitudinal motion obeys
\begin{equation}
 (m_v+m_a)\frac{dV}{dt}=(1-t_d)T_p-R_T.\label{eq:motion}
\end{equation}
At steady speed, acceleration vanishes. The immersed geometry and inflow still depend on displacement and trim. Their effects enter resistance and propulsive efficiency, so no additional weight-times-speed term belongs in horizontal towing power. Delivered propeller power $P_D$ satisfies
\begin{equation}
 P_D=\frac{P_E}{\eta_D},\qquad
 \eta_D=\eta_H\eta_O\eta_R,\qquad \eta_O=\frac{T_OV_A}{2\pi n Q_O},\qquad \eta_R=\frac{Q_O}{Q_p}.\label{eq:prop}
\end{equation}
Here $\eta_H$ is hull efficiency, $\eta_O$ open-water efficiency and $\eta_R$ relative rotative efficiency. Under thrust identity the open-water propeller develops $T_O=T_p$ at advance speed $V_A$ and shaft frequency $n$. Its torque $Q_O$ differs in general from the behind-hull torque $Q_p=P_D/(2\pi n)$. These quantities are unavailable. In particular, $1-s_c$ measures advance relative to pitch and cannot substitute for $\eta_O$.

Let subscript $0$ denote the historical reference at comparable speed, displacement, trim and environment. With equal water speed, fuel heating value and shaft transmission efficiency, Equation~\eqref{eq:energy} gives
\begin{equation}
 \frac{\dot m_f}{\dot m_{f,0}}=
 \frac{R_T}{R_{T,0}}\frac{\eta_{D,0}}{\eta_D}\frac{\eta_{E,0}}{\eta_E}.\label{eq:ratio}
\end{equation}
Taking natural logarithms gives three dimensionless changes, each positive for deterioration,
\begin{align}
 d_h &= \ln(R_T/R_{T,0}) &&\text{resistance increase},\\
 d_p &= \ln(\eta_{D,0}/\eta_D) &&\text{propulsive efficiency loss},\\
 d_e &= \ln(\eta_{E,0}/\eta_E) &&\text{engine conversion loss}.
\end{align}
Write $\mathbf d=(d_h,d_p,d_e)^\top$. The observed log ratios of fuel flow $y_F$ and delivered power $y_P$ would then be
\begin{align}
 y_F &=\ln(\dot m_f/\dot m_{f,0})=d_h+d_p+d_e,\label{eq:f}\\
 y_P &=\ln(P_D/P_{D,0})=d_h+d_p.\label{eq:p}
\end{align}
The matrix $A_2$ maps the three losses to these two observations,
\begin{equation}
 \begin{bmatrix}y_F\\y_P\end{bmatrix}
 =\underbrace{\begin{bmatrix}1&1&1\\1&1&0\end{bmatrix}}_{A_2}\mathbf d.
 \label{eq:rank}
\end{equation}
The observability of the underlying degradation states
can now be examined through the rank and null space
of the measurement sensitivity matrix, under the
assumption of locally constant degradation states. Specifically the rank of a measurement matrix establishes instantaneous identifiability, whereas general dynamic observability also depends on state evolution over time.
\par\smallskip\noindent\textbf{Observation 1\,-- Structural identifiability.}
\textit{Under comparable operating conditions and assuming
calibrated fuel-flow and delivered-power measurements,
engine conversion degradation and combined hydrodynamic
degradation are uniquely identifiable. However, individual
hull resistance and propulsive efficiency degradation
cannot be independently determined from these measurements
alone.}\par\smallskip

The rank of $A_2$ is two. Power identifies $d_h+d_p$ and the fuel--power difference identifies $d_e$. Moving the state along $(1,-1,0)^\top$ leaves both outputs unchanged. In practice, the dataset provides indicated load in place of measured power. We examine the proxy $y_P\approx\beta_L\ln(L/L_0)$ with load-to-power sensitivity $\beta_L$ of 0.7, 1 or 1.3. The proxy remains uncalibrated.

The report identifies $L$ only as a load indication. Its sensor and conversion to per cent are undocumented. If $L$ follows torque or mean effective pressure, the power ratio also requires $\ln(N/N_0)$ in log units. An engine-side measurement further assumes stable $\eta_S$. If a governor or fuel-rack indication responds to engine loss with sensitivity $\kappa$, the second row becomes $(1,1,\kappa)$ and the difference between rows measures $(1-\kappa)d_e$. An unknown $\kappa$ precludes a calibrated estimate of $d_e$. At $\kappa=1$ the two rows coincide. The sensitivity tests below vary the scale of $L$ and assume $\kappa=0$.

To examine whether speed could add independent information, consider a local force balance at fixed RPM in mode $c$. Let $m_c=\partial\ln R_T/\partial\ln V$ and $k_{T,c}=-\partial\ln[(1-t_d)T_p]/\partial\ln V$ be the resistance and negative effective-thrust elasticities. Assume a propulsive loss $d_p$ reduces log effective thrust by $\gamma_c d_p$, where $\gamma_c$ is a hypothetical sensitivity. For nonzero $b_c=m_c+k_{T,c}$, the log speed deficit $y_V=\ln(V_0/V)$ adds a third row,
\begin{equation}
 \begin{bmatrix}y_F\\y_P\\y_V\end{bmatrix}
 \simeq\underbrace{\begin{bmatrix}1&1&1\\1&1&0\\1/b_c&\gamma_c/b_c&0\end{bmatrix}}_{A_c}
 \mathbf d,\qquad \det A_c=\frac{\gamma_c-1}{b_c}.\label{eq:augment}
\end{equation}

Rows one and two compare equal water speeds. Row three uses a separate reference at equal RPM. This combination assumes that $\mathbf d$ is locally unchanged across the small difference in operating points. If all three comparisons were made at equal RPM, the first two log ratios would also contain $-(m_c+1)y_V$ to first order, holding the reference efficiencies locally constant.
\par\smallskip\noindent\textbf{Observation 2\,-- Restoration of observability.}
\textit{Independent estimation of hull, propulsive and
engine degradation becomes theoretically feasible when
additional measurements provide sufficiently distinct
and known sensitivities to the underlying degradation
mechanisms. As these sensitivities approach linear
dependence, practical estimation becomes increasingly
ill-conditioned.}\par\smallskip

If $\gamma_c=1$, the third row repeats the hydrodynamic combination already measured by power. Changing loading conditions helps only if the resulting measurements have different sensitivities. Reconstructing slip from speed at the same RPM and pitch adds no such direction. We therefore retain Equation~\eqref{eq:rank} for the daily analysis and use Equation~\eqref{eq:augment} only to test sensitivity.

\subsection{What each new report contributes}\label{sec:bayes}
A fleet manager needs a prediction before seeing the next outcome. We propagate the previous state distribution to the next observation date, predict the fuel and load deviations at the reported operating point and only then incorporate the observations. The historical reference stays fixed throughout.

We refit Equations~\eqref{eq:model}--\eqref{eq:ridge} separately to $\ln F$, $\ln L$ and $\ln V_w$. The first two models replace $N$ by unlogged $V_w$ in $\mathbf x$, including its square and interactions after standardisation. The third retains $N$. The same forward selection and support rules apply to each target. The selected $\lambda$ values are 0.1, 1,000 and 1,000, respectively. This load model differs from the native-unit load benchmark at given RPM.

For each mode $c$ we form log errors in that order, observed minus fitted for fuel and load, fitted minus observed for speed. On complete triples of forward reference errors we calculate the three marginal medians and the sample covariance $\Sigma_c$, adding $0.002^2 I_3$ to the covariance. Off-diagonal terms retain the dependence induced by shared inputs, including reconstructed speed. We subtract these medians from subsequent errors.

On date $t$ we require support for both fuel and load. We average their centred log errors within each engine-on segment and then equally across segments in that mode. Denote the resulting pair by $\mathbf r_{t,c}$ and let $D_2=\operatorname{diag}(1,\beta_L)$. The observation in Equation~\eqref{eq:walk} is $\mathbf y_{t,c}=D_2\mathbf r_{t,c}$, with $\beta_L=1$ unless stated otherwise. For zero-mean process noise $\mathbf w_t$ and observation noise $\mathbf v_{t,c}$, we use
\begin{equation}
 \mathbf d_t=\mathbf d_{t-1}+\mathbf w_t,\qquad
 \mathbf y_{t,c}=A_2\mathbf d_t+\mathbf v_{t,c}.\label{eq:walk}
\end{equation}
The initial mean is zero and the covariance is $0.10^2 I_3$, with $I_r$ the identity matrix of order $r$. For $\Delta t$ elapsed days, process covariance is $Q_t=0.015^2(\Delta t/30) I_3$. Superscripts $-$ and $+$ denote the distribution before and after a measurement. The mean $\mu$ carries forward and covariance $P$ grows by $Q_t$ between observations.

Let $R_c$ be the leading two-by-two block of $\Sigma_c$. We use $R=4q_t D_2R_cD_2^\top$, where $q_t$ counts modes observed that day. Thus changing $\beta_L$ scales both the load residual and its uncertainty. The factor of four limits the weight assigned to serially correlated reports. It is a working assumption, tested against factors of one and eight.

Suppressing date and mode indices, the Gaussian update with gain $K$ follows \citet{kalman1960}
\begin{align}
 K&=P^-A_2^\top(A_2P^-A_2^\top+R)^{-1},\\
 \mu^+&=\mu^-+K(\mathbf y-A_2\mu^-),\qquad
 (P^+)^{-1}=(P^-)^{-1}+A_2^\top R^{-1}A_2.\label{eq:update}
\end{align}
In Equation~\eqref{eq:update}, the last term identifies which uncertainties a report can reduce. With equal independent starting variances and isotropic process noise, the data update $d_h+d_p$ and $d_e$ while leaving the variance of $d_h-d_p$ unchanged at each update. During gaps, uncertainty grows. Greater precision in the observable combinations does not guarantee a better forecast.

All same-day predictions precede all same-day updates. We compare them with a zero residual and the last observed residual in the same mode within 30 days. The primary model shares $\mathbf d_t$ across modes. As a check we allow separate combined losses $g_c=d_{h,c}+d_{p,c}$ and a common $d_e$. Mode $c$ then observes $(g_c+d_e,g_c)^\top$. The two $g_c$ start independently, each with twice the initial and process variance of a single component. This preserves the marginal variance of the original sum.

The monthly benchmark requires at least five reports per mode and month supported for all three log models, even when using only two rows. We average within segments and then equally across segments. The speed observation is the centred deficit $\widehat{\ln V_w}-\ln V_w$ at reported RPM. With $D_3=\operatorname{diag}(1,\beta_L,1)$ we use $D_3\Sigma_c D_3^\top$ or its leading two-by-two block. We retain the report-level covariance without daily inflation or division by sample size, since reports from a passage may share errors. Intervals are conditional on this choice.

For monthly initial standard deviations $\sigma_j$, the independent monthly process standard deviations are $0.015\sigma_j/0.10$. The equal prior uses $\sigma_j=0.10$. Hull and propeller priors use $(0.16,0.04,0.10)$ and $(0.04,0.16,0.10)$, respectively. For Equation~\eqref{eq:augment}, scenario A assigns $(b_c,\gamma_c)=(3,0.5)$ in ballast and $(4,2)$ when laden. Scenario B interchanges the two $\gamma_c$ values. A higher-drift case replaces 0.015 by 0.035 in scenario A.

\subsection{Longitudinal assessment and forecast tests}
Annual and quarterly summaries require at least five supported observations per mode and target. For annual 90\% intervals we resample whole engine-on segments within year and mode, using 500 replicates and at least three segments. This preserves some serial dependence within a voyage. It excludes uncertainty in the fitted reference and environmental correction. A fixed loading mix weights ballast and laden scores by their reference proportions, $248/540$ and $292/540$, only when both are available.

For monthly forecasts, persistence carries forward the last observation. A Theil--Sen trend \citep{sen1968} uses up to 12 valid months from the preceding 18, with at least six observations. We skip forecasts when the latest observation is over three months old. At eight or more common rolling forecast origins we select the lower mean absolute error (MAE), otherwise persistence. Historical selection and error bands reuse the same errors, limiting claims about future coverage.

Finally, we test whether the assumed \emph{Reference Voyage} of 1--23 January 2011 could replace the broader benchmark. We compare locally matched reports and separately refit the reference over 26 January 2011--1 June 2013, excluding the complete initial sailing leg. This refit includes the pooled limit ($\lambda=10^{12}$) and selects the final penalty by four forward splits. For each target the offset is the median signed error on the Reference Voyage, using the same adverse direction as before, in slip fractions or natural log units.

For the monthly transfer test we subtract the laden offset from each corresponding signed log error in place of the forward median. We add a time-invariant offset error to the observation equation, with zero initial mean, no process noise and independent initial variances
\[
 s_j^2+\delta_j^2+0.01^2.
\]
Here $s_j$ is the standard deviation of 600 offset estimates obtained by circular resampling in blocks of three successive reports. The term $\delta_j$ is the larger absolute change in offset when extending the initial window through 25 January or using the pooled fit. The wide case adds $0.10^2$ to each variance. For log fuel, load and speed, respectively, the offsets are $0.1714$, $0.1165$ and $-0.0642$. The allowances cannot remove extrapolation bias.

The two-mode transfer applies the same offset and its uncertain correction to both modes. The laden-only run omits ballast updates. Both start in January 2011 and propagate the state until holdout observations begin. The refit alone starts in June 2013, centres on its own forward errors and uses no offset state.

\section{Results}\label{sec:results}
\subsection{Operating regimes and fuel demand}
The two operating regimes differ mainly in engine setting. The larger group comprises 1,961 reports averaging 73.88 RPM, 57.34\% indicated load and 42.96 t/24\,h of fuel. The other 203 reports average 82.84 RPM, 67.88\% load and 55.53 t/24\,h. These groups describe operating choices. They do not establish different machinery conditions.

The simple cubic RPM benchmark reduces fuel MAE from 1.770 to 1.548 t/24\,h relative to a linear RPM fit on the same 1,623 holdout reports. A pooled boosted model using RPM, load and environmental inputs gives 2.291 t/24\,h. The cubic fit is useful for predicting fuel at a known shaft speed. It cannot reveal whether more shaft speed is now needed to achieve the same passage speed. Figure~\ref{fig:curves} shows why these comparisons must be distinguished.

\plotfig{.94}{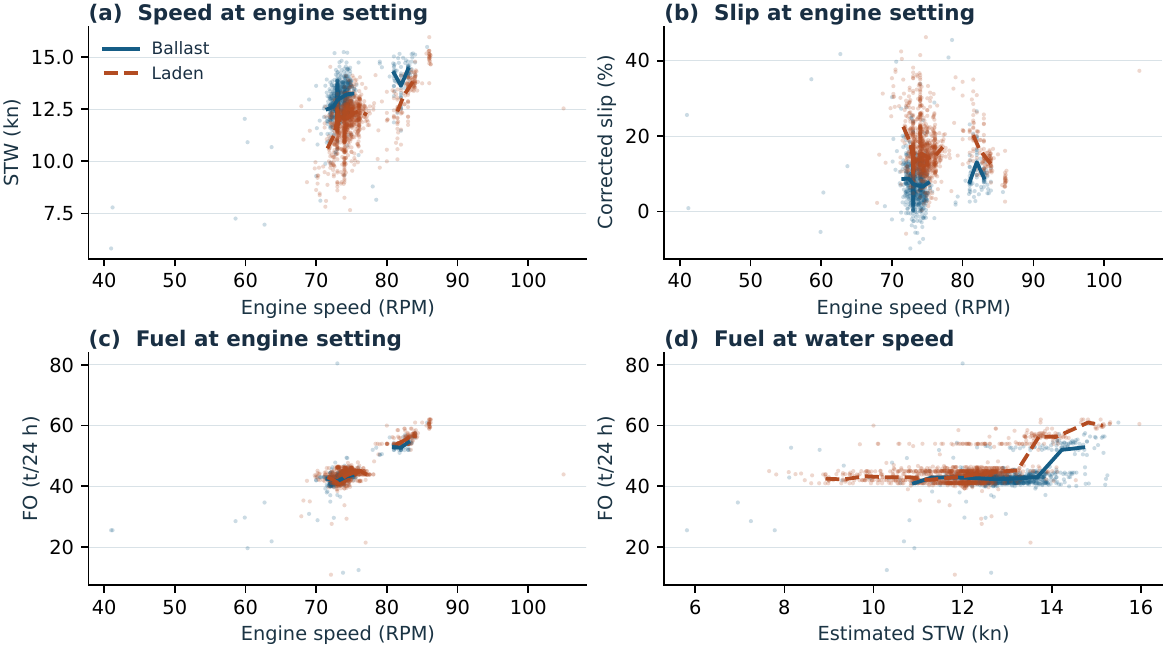}{Observed speed, corrected slip and fuel use by loading condition. Lines show medians in 1 RPM or 0.5 kn bins containing at least ten reports per mode.}{curves}

\subsection{Propeller slip and environmental correction}\label{sec:slip}
Reported slip agrees with the SOG reconstruction in 2,162 of 2,164 reports. The median absolute discrepancy is 0.0511 pp. On 5 January 2011 the reported value was zero against a reconstructed 12.20\%. On 9 May 2017 it was 92.17\% against 15.77\%. We exclude these two slip values while retaining other valid channels. Negative apparent slip alone is insufficient grounds for exclusion because a following current can raise SOG above the nominal pitch speed.

\plotfig{.98}{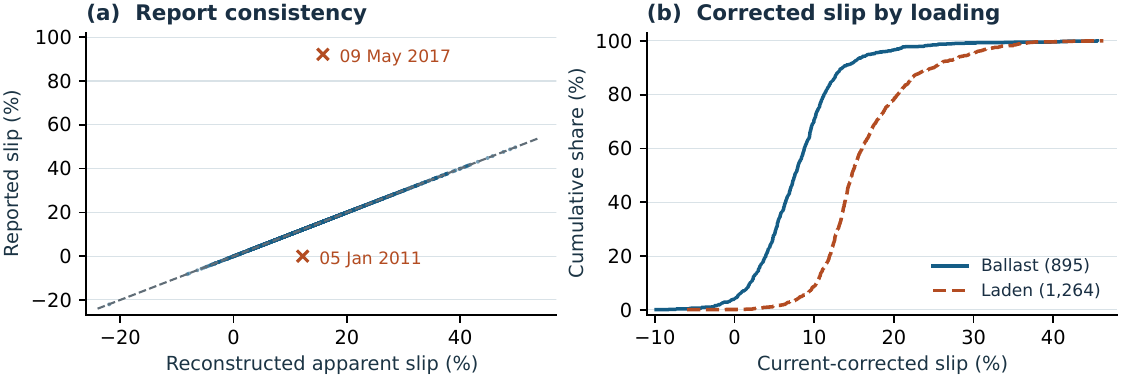}{Slip audit and loading dependence. (a) Crosses identify the two inconsistent reports. The dashed line marks equality. (b) Among consistent reports, the laden distribution shifts towards higher corrected slip. Three intermediate reports are omitted from panel (b).}{slip}

Mean corrected slip is 12.83\% across consistent reports. The qualified dataset gives mean effective advance of 5.129 m per revolution and mean STW of 12.413 kn. The ballast and laden mean slips are 7.99\% and 16.26\%, respectively (Figure~\ref{fig:slip}). A common slip threshold would therefore flag many laden reports solely because the vessel is operating at greater draft.

On 1,622 holdout reports, direct pooled histogram gradient boosting prediction of corrected slip gives an MAE of 4.49 pp. This sample includes two intermediate reports. The pooled quadratic in Table~\ref{tab:hier} gives 3.98 pp across the 1,620 classified reports. Reconstructing slip from the pooled boosted STW prediction gives 5.06 pp. Reversing the assumed current convention raises the direct model error to 6.71 pp. Lower prediction error under the assumed convention cannot establish the direction of the reported current. Since daily errors span several percentage points, a persistent departure from the loading-specific reference provides a stronger reason to investigate than one high value.

\subsection{Ballast and laden comparisons}
Mean draft rises from 8.59 m in ballast to 16.79 m when laden. At comparable RPM the laden vessel loses 0.99 kn and slip rises by 7.75 pp across 755 pairs representing 83 laden legs. At comparable water speed, the laden vessel uses an additional 1.79 t/24\,h across 441 pairs representing 74 laden legs. Table~\ref{tab:match} shows that both contrasts persist when the 643 reports above Beaufort 5 are excluded and when the screen is tightened further.

The RPM pairs use 350 distinct ballast reports from 78 legs. The STW pairs use 233 from 70 legs. The conditional 90\% intervals are $[-1.08,-0.89]$ kn for speed, $[7.13,8.39]$ pp for slip and $[0.95,2.66]$ t/24\,h for fuel. Repeating the matching with 22--26 sailing hours gives $-0.98$ kn, $+7.70$ pp and $+1.64$ t/24\,h. Reversing the current convention and rematching gives $-1.05$ kn, $+8.16$ pp and $+1.99$ t/24\,h. The direction of each contrast persists.

\begin{table}[!htbp]\centering\small
\caption{Laden minus ballast contrasts, averaged equally across represented laden legs. Each weather restriction changes the matched population.}\label{tab:match}
\begin{tabular*}{.96\linewidth}{@{\extracolsep{\fill}}lrrrrr@{}}\toprule
&\multicolumn{3}{c}{Matched on RPM}&\multicolumn{2}{c}{Matched on STW}\\
\cmidrule(lr){2-4}\cmidrule(lr){5-6}
Weather & Pairs & STW (kn) & Slip (pp) & Pairs & FO (t/24\,h)\\\midrule
All reports & 755 & $-0.99$ & $+7.75$ & 441 & $+1.79$\\
Beaufort $\leq5$ & 602 & $-0.96$ & $+7.51$ & 360 & $+1.74$\\
Beaufort $\leq4$ & 338 & $-0.91$ & $+7.27$ & 230 & $+1.93$\\\bottomrule
\end{tabular*}\end{table}

Over the full holdout the partially pooled reference improves on separate quadratic fits for most targets. The advantage narrows on supported reports (Table~\ref{tab:hier}). Partial pooling gives each loading mode its own departures from a shared curve. It does not solve the shortage of comparable ballast observations. Joint slip and fuel support covers only 215 of 647 ballast reports (33.2\%) compared with 664 of 974 laden reports (68.2\%). Two intermediate holdout reports have no assigned mode.

For ballast FO the separate fit's MAE falls from 5.60 to 2.83 t/24\,h on support. The pooled fit gives the smallest supported error for this target. For laden FO the separate and partially pooled errors agree to two decimal places. Reducing the wind coordinates to the two components in the distance test changes joint coverage to 181 and 655 reports, respectively. The choice of distance affects which passages receive a score.

\begin{table}[!htbp]\centering\small
\caption{Holdout MAE on all eligible / supported reports. The three quadratic fits and the mode-specific boosted fit use the same target-specific evaluation sets. Slip, STW and load are conditioned on RPM. Counts follow the same order.}\label{tab:hier}
\footnotesize\setlength{\tabcolsep}{2.8pt}
\begin{tabular*}{\linewidth}{@{\extracolsep{\fill}}llrrrrr@{}}\toprule
Metric & Mode & Reports & Pooled & Separate & Partial & Boosted\\\midrule
Slip (pp) & Ballast & 647/217 & 4.334/3.471 & 6.288/4.769 & 4.345/3.472 & 5.213/6.085\\
 & Laden & 973/676 & 3.750/3.236 & 4.806/3.237 & 3.746/3.235 & 4.018/4.026\\
FO at STW (t/24\,h) & Ballast & 647/266 & 2.756/2.412 & 5.595/2.834 & 3.015/2.638 & 3.283/3.032\\
 & Laden & 974/713 & 3.238/2.901 & 3.554/2.867 & 3.183/2.870 & 3.759/2.905\\
STW (kn) & Ballast & 647/217 & 0.586/0.466 & 0.771/0.657 & 0.586/0.467 & 0.945/1.018\\
 & Laden & 974/676 & 0.544/0.464 & 0.652/0.458 & 0.544/0.464 & 0.617/0.585\\
Load (pp) & Ballast & 647/217 & 2.010/1.804 & 3.257/1.722 & 2.015/1.796 & 3.301/2.379\\
 & Laden & 974/676 & 2.378/1.993 & 2.421/1.989 & 2.372/1.990 & 2.052/2.006\\\bottomrule

\end{tabular*}
\end{table}

Refitting after weather screening also changes which observations can be scored. At Beaufort 5 or below, on common support, the refitted ballast fuel MAE rises from 2.10 to 2.18 t/24\,h, while laden MAE falls from 2.68 to 2.52. Laden slip MAE barely changes, from 2.76 to 2.77 pp. A weather threshold reduces exposure to severe conditions but cannot correct errors in water speed, wave incidence or the reported wind.

\subsection{Vessel performance from 2011 to 2020}\label{sec:decade}
The first two years establish the vessel's operating history. Figure~\ref{fig:decade} separates the full record of speed and daily fuel from the shorter period over which out-of-sample comparisons are possible. In 2011 the laden vessel averaged 12.93 kn through water and 48.23 t/24\,h. Its ballast means were 13.27 kn and 44.30 t/24\,h. Changes in these raw means combine the effects of operating policy, environment and vessel condition.

\plotfig{.94}{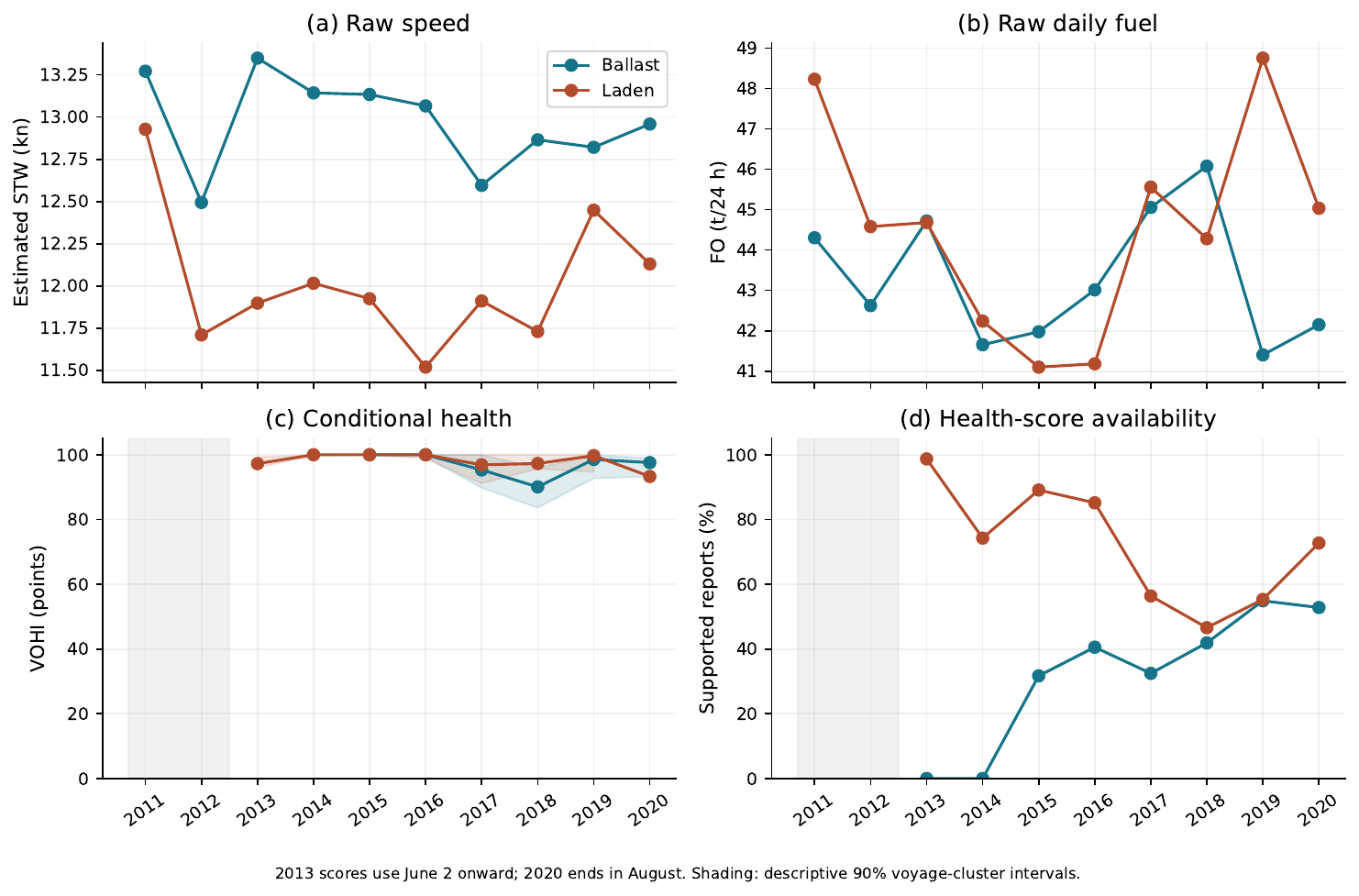}{Annual operating history. The upper panels show observed means. The lower panels show median operational health and holdout coverage. Shaded bands represent 90\% segment-bootstrap intervals where at least three segments are available.}{decade}

Table~\ref{tab:annual} shows a non-monotonic trajectory. From 2016 to 2018 the laden median slip departure rises from 0.95 to 3.44 pp, then falls to 0.04 pp in 2020. The 2018 estimate comes from 91 reports with a segment-bootstrap interval of $[-0.37,4.78]$ pp. The corresponding fuel deviation moves from $-3.56$ to $-0.86$ and then $+0.69$ t/24\,h. By the end of the record, slip is near the historical prediction while fuel demand at a given water speed has risen.

\begin{table}[!htbp]\centering\small
\caption{Annual holdout medians by loading condition. Counts give reports scored for VOHI over eligible reports. Slip (pp) and fuel at water speed (t/24\,h) each use their own supported reports.}\label{tab:annual}
\begin{tabular*}{.96\linewidth}{@{\extracolsep{\fill}}lrrrrrr}\toprule
& \multicolumn{3}{c}{Ballast} & \multicolumn{3}{c}{Laden}\\
\cmidrule(lr){2-4}\cmidrule(lr){5-7}
Year & Scored/eligible & Slip & FO & Scored/eligible & Slip & FO\\\midrule

2013 & 0/46 & -- & -- & 77/78 & 1.5 & 0.2\\
2014 & 0/85 & -- & -- & 75/101 & 0.9 & -2.9\\
2015 & 26/82 & -3.5 & -2.0 & 90/101 & -0.6 & -3.4\\
2016 & 58/143 & -0.3 & -0.7 & 109/128 & 1.0 & -3.6\\
2017 & 25/77 & 0.5 & 1.1 & 97/172 & 2.5 & -2.1\\
2018 & 31/74 & 1.8 & 1.4 & 82/176 & 3.4 & -0.9\\
2019 & 28/51 & 0.8 & -0.8 & 78/141 & 1.6 & -0.2\\
2020 & 47/89 & -3.5 & 0.0 & 56/77 & 0.0 & 0.7\\
\bottomrule\end{tabular*}
\par\footnotesize The first period starts on 2 June 2013 and the last ends in August 2020. Dashes indicate fewer than five observations.
\end{table}

Differences in coverage matter. Restricting the 2018 laden comparison to reports supported for speed, slip and fuel reduces the median slip departure from 3.44 to 2.48 pp. On that same three-target basis, the 2020 laden estimates are $-0.03$ pp for slip and $+1.03$ t/24\,h for fuel. The direction of the change persists, but its magnitude depends on the reports included.

In ballast, the annual median VOHI falls from 100 in 2016 to 90.08 in 2018, then returns to 97.58 in 2020. No ballast report received a joint score in the 2013 holdout or in 2014. Figure~\ref{fig:quarterly} shows that only 11 quarters support a fixed loading mix. Interpolating the other quarters would conceal how little comparable operating history was available.

Draft explains much of the early gap. The 248 ballast reference reports give a 1st--99th percentile range of 8.15--10.09 m. Of the first 131 ballast holdout reports (46 in 2013 and 85 in 2014), 123 fall outside these bounds. The median is 7.65 m. Fourteen fail the RPM bounds and eleven the trim bounds, with overlap. Three pass the fuel screen at STW and none passes the slip screen at RPM. A fuel comparison can therefore be available even when VOHI is withheld.

\plotfig{.95}{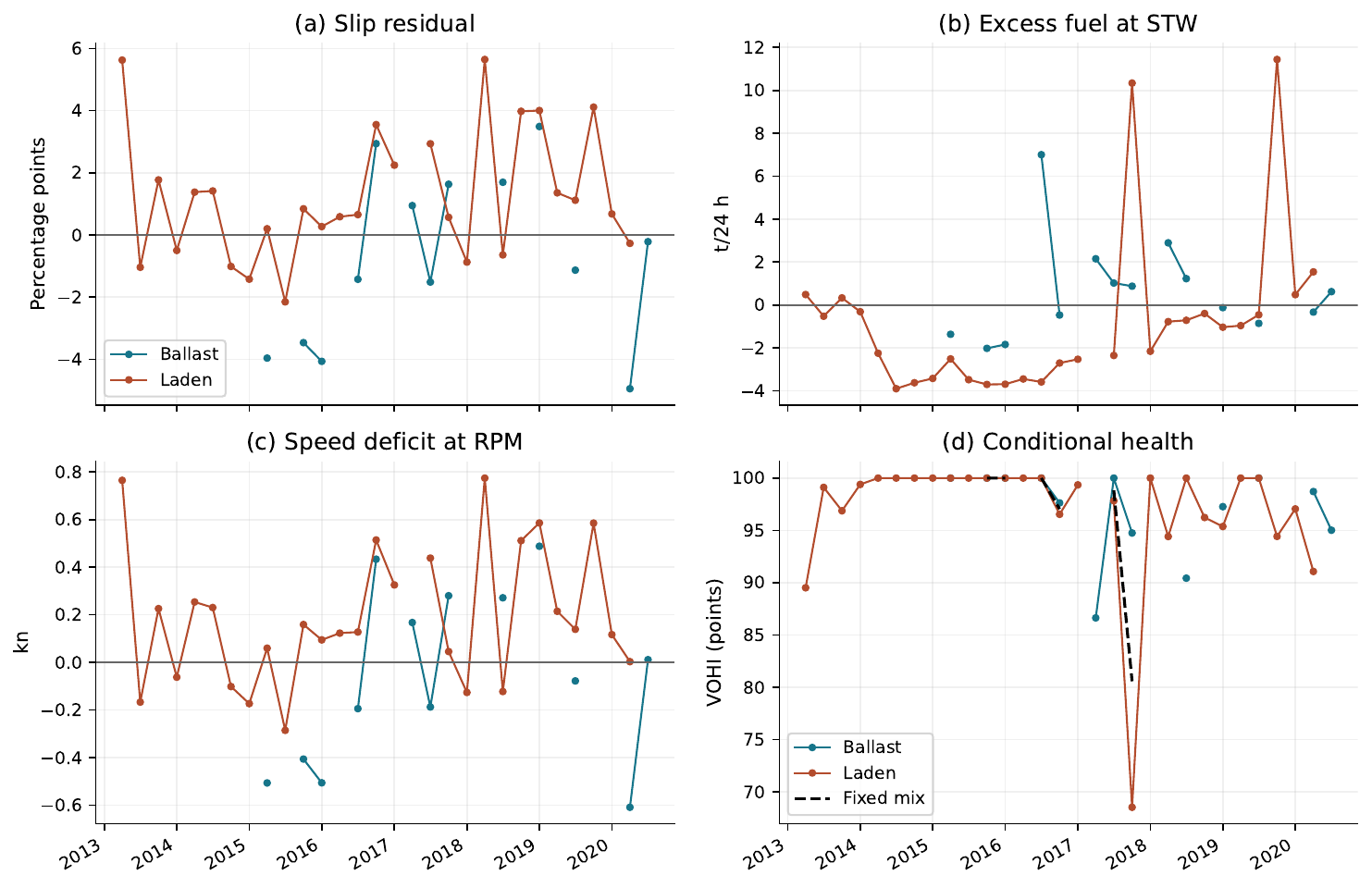}{Quarterly deviations and operational health by loading condition. Positive residuals indicate adverse changes. Gaps mark insufficient support. The fixed-mix series requires at least five scored reports in each mode.}{quarterly}

\lead{Change in the final year}
We compare 12 August 2018--11 August 2019 with 12 August 2019--11 August 2020. Table~\ref{tab:windows} uses the same partially pooled models as Table~\ref{tab:annual}, with mode-specific boosting as a check. Among supported laden reports the mean FO deviation at STW rises from $-0.98$ to $+3.04$ t/24\,h. The median rises from $-0.71$ to $+1.16$. The mean corrected slip deviation falls by 1.63 pp, although its interval includes zero.

The largest quarterly median laden fuel excess in these windows occurs in October--December 2019 ($+11.44$ t/24\,h, 37 supported reports). Omitting that quarter reduces the increase in the mean to 1.15 t/24\,h for partial pooling and 1.49 for boosting. With 22--26 h reports and the original fits the corresponding increases are 3.95 and 3.98. The boosted increase of 4.04 over the full windows is close to the primary result. The size of the shift depends more on the quarter included and the measure of central tendency than on this choice of model. Only four and five segments contribute to the two laden fuel estimates. The data do not establish a sustained increase of four tonnes per day.

For each mode and target we resample whole engine-on segments from the union of the two windows, preserving the dates of reports in any segment spanning the boundary. We retain 5,000 draws with both windows represented and calculate report-weighted changes with the reference fixed. The intervals are descriptive given the small number of segments. Appendix~\ref{app:checks} gives sample sizes, both estimates and calibration details.

\lead{Fuel over supported operating hours}
For supported report $i$, multiplying fuel deviation $e_{F,i}$ in t/24\,h by sailing hours $h_i$ divided by 24 gives the signed contribution in tonnes. Figure~\ref{fig:exposure} accumulates these contributions and, separately, their positive parts. The signed total is $+204$ t in ballast and $-748$ t when laden. Earlier negative deviations more than offset the recent laden increase. Positive departures alone total 451 and 640 t, respectively. Neither total measures fuel that maintenance would necessarily save.

\plotfig{.89}{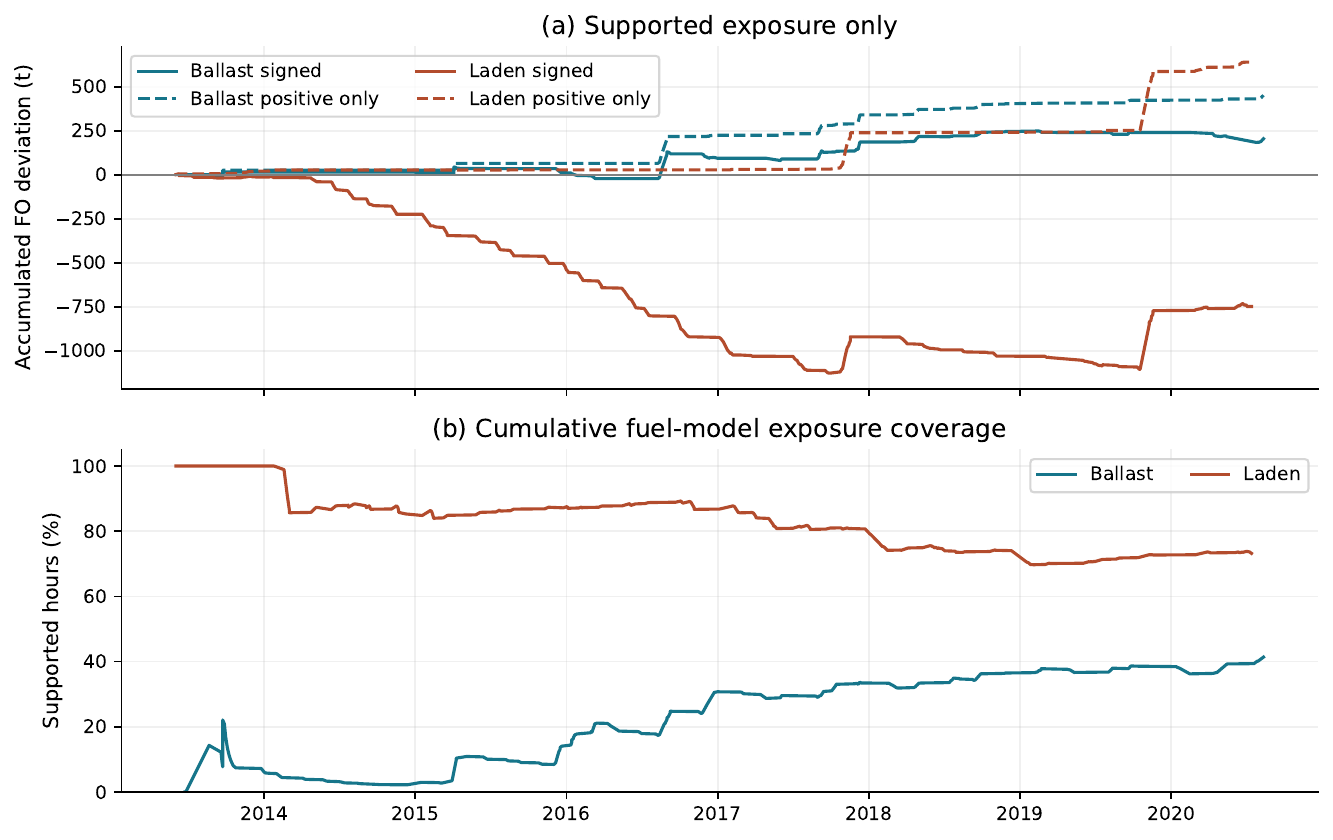}{Cumulative fuel deviations over the holdout and the fraction of eligible hours represented. The reference covers 6,377 of 15,415 h in ballast and 16,977 of 23,191 h when laden. Unsupported intervals add no evidence to either fuel total.}{exposure}

\subsection{What can be inferred about individual losses?}
In Figure~\ref{fig:latent}, changing the prior shifts the estimated resistance and propulsive losses in opposite directions. Their sum remains relatively stable. The equal-prior August 2020 means for $d_h$ and $d_p$ are both 0.0190. That equality follows from model symmetry. It offers no evidence that the physical contributions were equal. The 90\% interval for their sum includes zero.

\plotfig{.97}{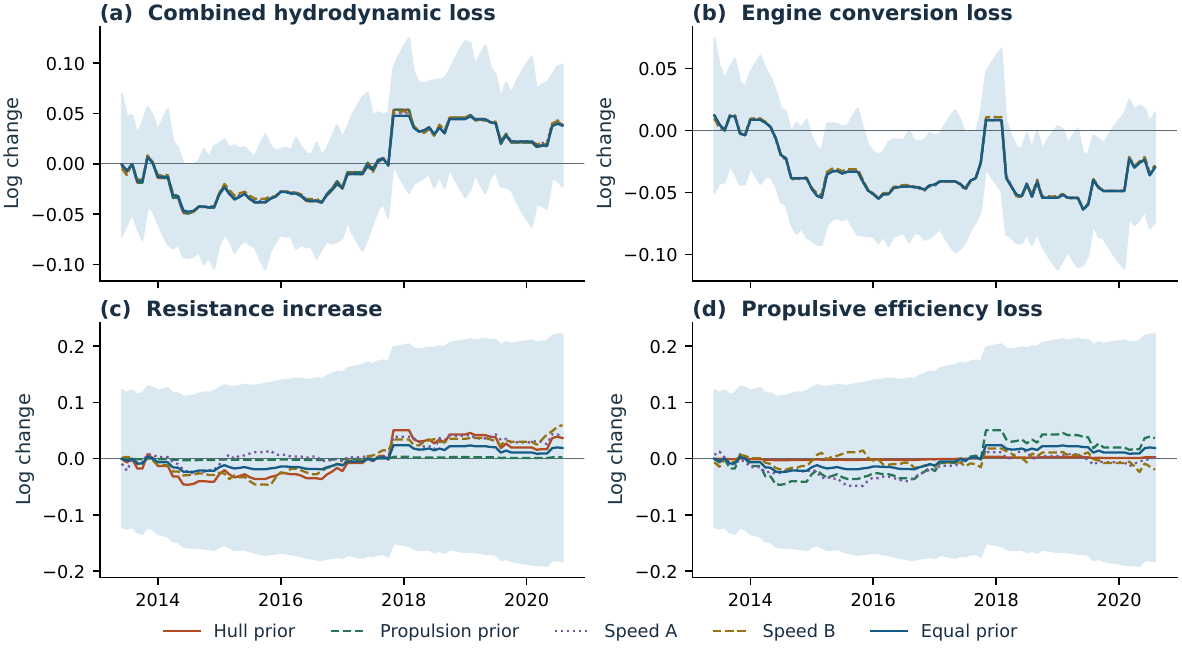}{Monthly posterior means. Shading gives the equal-prior 90\% interval. The two speed scenarios assume different thrust responses. The individual losses depend more on the choice of prior than their sum does.}{latent}

A synthetic test illustrates the risk of over-interpreting the split. For each scenario, 150 simulated sequences used 12 alternating loading observations and true log changes $(d_h,d_p,d_e)=(0.12,0.04,0.06)$. Under the propeller-dominant prior the nominal 90\% intervals covered the true resistance change in none of the sequences and the propulsive change in only one. Even accurate recovery of engine loss in simulation would leave the vessel's load-to-power calibration untested.

Table~\ref{tab:synthetic} gives coverage for all nine runs. We generated observations by multiplying the fixed true state by the stated matrix and adding independent zero-mean Gaussian errors with the monthly covariance for the corresponding mode. Each sequence starts in ballast. The simulation uses no process noise, so the two runs with the scenario A observation matrix and equal priors differ only through simulation variation. They cannot test tracking of a changing state.

\subsection{Reference Voyage sensitivity}
The 1--23 January 2011 Reference Voyage contains 20 qualifying reports, all laden, including 19 consistent slip values. Draft is 14.25 m and mean engine speed is 86.03 RPM. Correcting for current reduces the standard deviation of speed from 0.634 to 0.288 kn. The narrow initial operating range is evident in Figure~\ref{fig:anchor}.

\plotfig{.89}{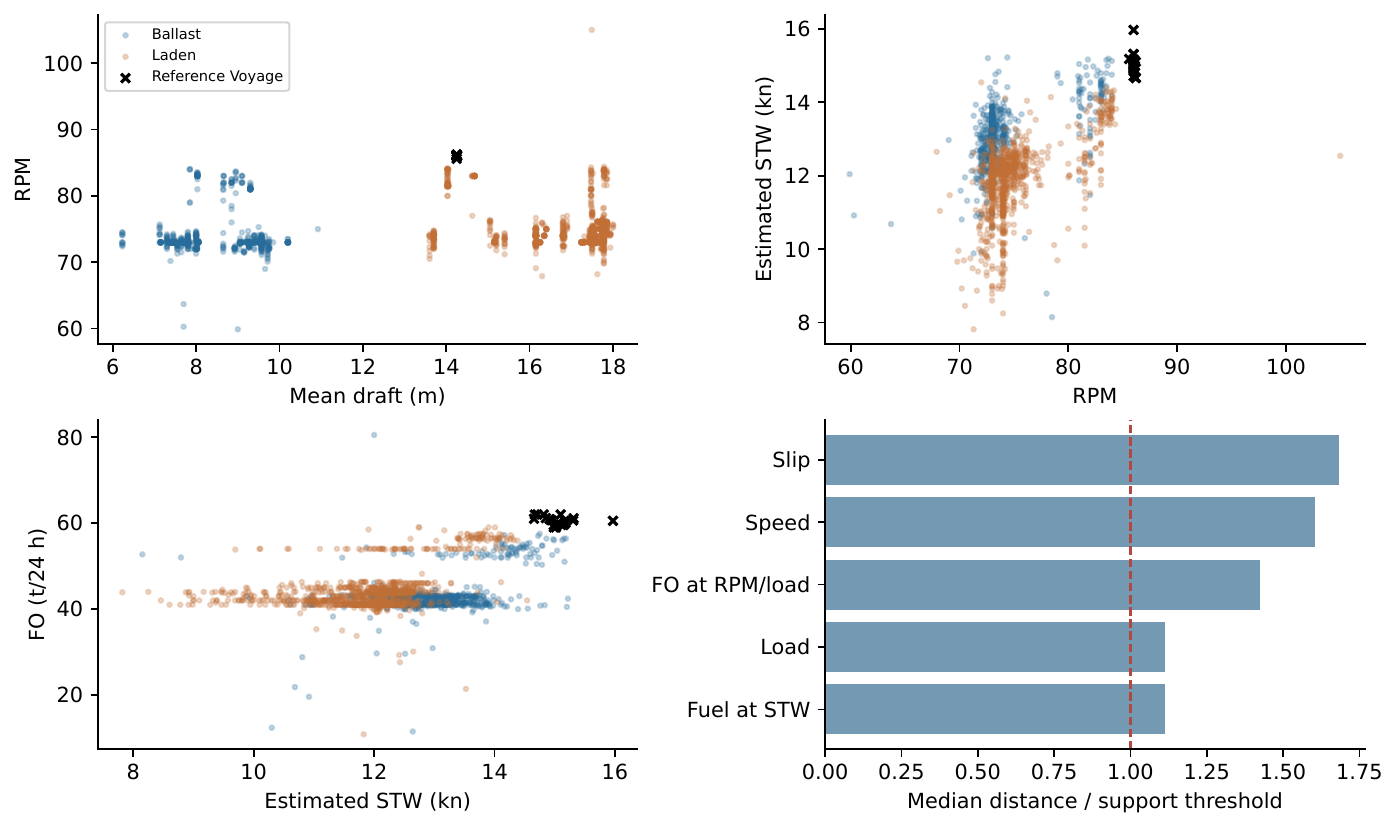}{Reference Voyage compared with later operating conditions. The distance ratio in the final panel compares neighbour distance with its reference threshold. A ratio above one fails that test. All predictors must also satisfy their individual bounds.}{anchor}

With draft and trim tolerances of 0.5 m, a 2 RPM tolerance and environmental matching, only five pairs remain. They involve four distinct initial reports and two later voyages. Averaging by later voyage gives 1.14 kn less STW, 4.94 pp higher slip and 3.75 pp higher indicated load. Although daily fuel use falls by 3.09 t, fuel per water-relative nautical mile rises by 4.38 kg. A slower passage explains how these two measures can move in opposite directions.

None of the initial observations meets the full support criteria of the refitted reference. As Table~\ref{tab:states} shows, transferring their offset shifts the combined hydrodynamic estimate from $+0.0341$ to $-0.0676$. The sign reversal depends on extrapolation, and widening the assumed offset uncertainty brings zero back inside the interval. The Reference Voyage provides a useful local comparison. The broader historical reference remains the basis for daily monitoring.

\begin{table}[!htbp]\centering\small
\caption{August 2020 monthly posterior estimates in natural log units. Transfer scenarios apply a Reference Voyage offset to a refitted reference. Only the combined hydrodynamic state is shown for these scenarios.}\label{tab:states}
\begin{tabular*}{.96\linewidth}{@{\extracolsep{\fill}}lrr}\toprule
Scenario/state & Mean & Conditional 90\% interval\\\midrule
Historical resistance change & 0.0190 & [$-$0.1826, 0.2205]\\
Historical propulsive loss & 0.0190 & [$-$0.1826, 0.2205]\\
Historical engine loss & $-$0.0296 & [$-$0.0737, 0.0146]\\
Historical combined loss & 0.0379 & [$-$0.0224, 0.0983]\\
Refitted reference alone & 0.0341 & [$-$0.0238, 0.0920]\\
Anchor transfer, both modes & $-$0.0676 & [$-$0.1301, $-$0.0052]\\
Anchor transfer, laden only & $-$0.0646 & [$-$0.1402, 0.0109]\\
Wide anchor sensitivity & $-$0.0597 & [$-$0.2018, 0.0823]\\\bottomrule

\end{tabular*}
\end{table}

\subsection{Daily updating and forecast performance}
On 904 supported days the estimator updates the combined hydrodynamic and engine states (Figure~\ref{fig:daily}). The standard deviation of $d_h+d_p$ falls from 0.1415 to 0.0758 at the first update and reaches 0.0261 on 11 August 2020. The final mean is 0.0407 with a conditional 90\% interval of $[-0.0022,0.0835]$. The corresponding engine estimate is $-0.0360$ with interval $[-0.0670,-0.0051]$. This apparent improvement depends on the load proxy. The unobserved difference $d_h-d_p$ gains no precision from the measurements.

Table~\ref{tab:beta} shows the effect of changing the load scale. At $\beta_L=0.7$ the daily engine interval includes zero. At 1.3 the combined hydrodynamic interval lies above zero. All three monthly intervals for each quantity include zero. Even at unit sensitivity the final daily standard deviation of $d_h+d_p$ varies from 0.0190 to 0.0261 to 0.0303 for covariance multipliers of one, four and eight. The apparent engine improvement therefore requires independent verification.

\plotfig{.90}{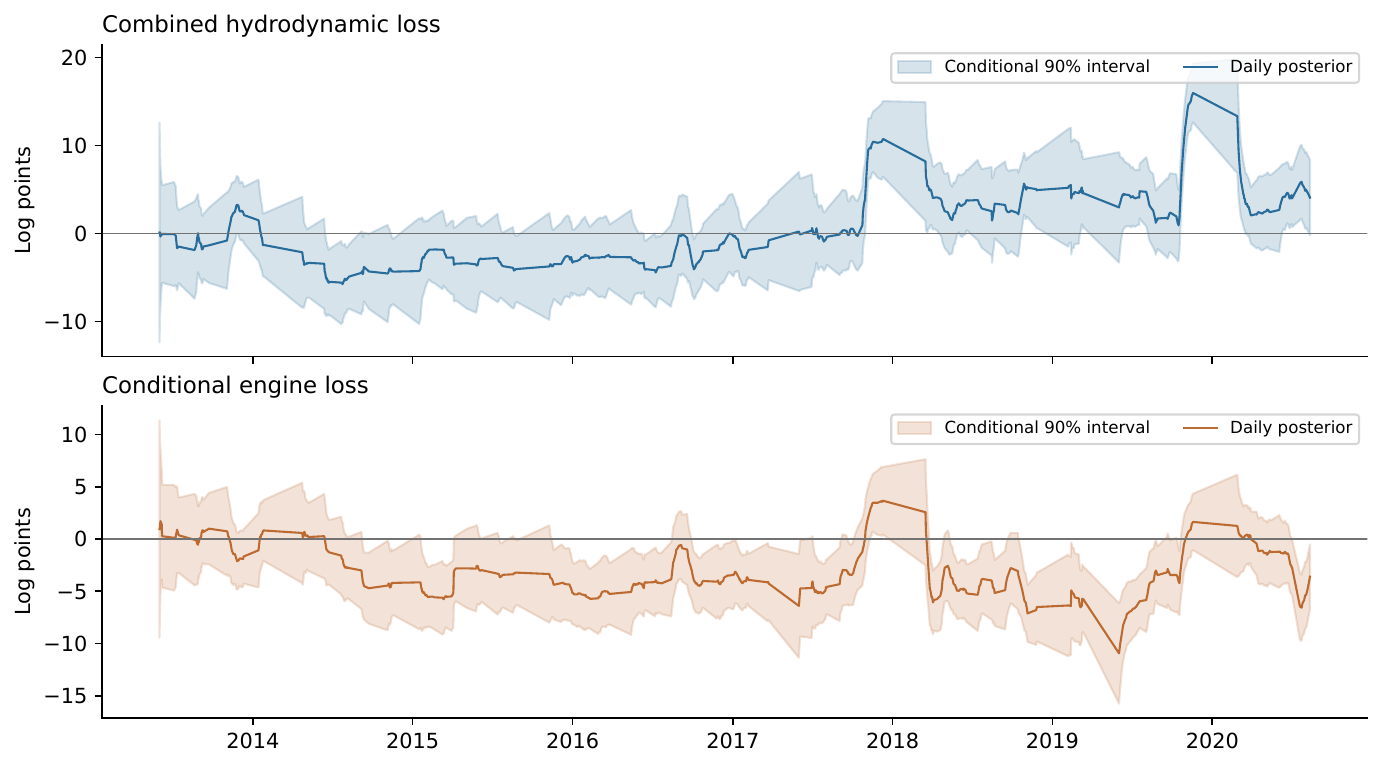}{Sequential estimates through 11 August 2020. Bands give conditional 90\% intervals for the combined hydrodynamic and engine log changes, expressed on a percentage scale. The filter uses fuel and load residuals only.}{daily}

Table~\ref{tab:dailybayes} addresses a different question. How accurately did the estimate available before each report predict its residuals? Bayesian updating improves on a fixed zero residual for both laden targets but increases ballast fuel error. Recent same-mode persistence performs best in all four comparisons, including at the alternative noise scales. A shared random walk may miss short-term voyage effects. The 663 laden updates outnumber the 241 ballast updates. In 2017 and 2018 the median fuel deviations even have opposite signs across modes. A shared state can carry a laden departure into a ballast prediction. Immersion of the hull between the two waterlines, the frictional share of resistance and propeller inflow all change with draft.

Allowing separate hydrodynamic states with a common engine loss lowers the laden fuel error from 3.06 to 2.99 but raises the ballast fuel error from 6.28 to 6.48. Thus sharing alone does not explain the poor ballast predictions. For daily use we would retain persistence as a forecast benchmark and use the posterior to express uncertainty about the longer-term state.

\begin{table}[!htbp]\centering\small
\caption{Pre-update mean absolute errors in log-percentage points, defined as 100 times absolute log error. Of 904 updates, 48 (20 ballast, 28 laden) lacked a same-mode observation within 30 days. All methods use the remaining 856 days.}\label{tab:dailybayes}
\begin{tabular*}{.96\linewidth}{@{\extracolsep{\fill}}llrrrrr}\toprule
Mode & Target & Days & Fixed zero & Persistence & Shared state & Separate $g_c$\\\midrule
Ballast & FO & 221 & 5.27 & 3.94 & 6.28 & 6.48\\
Ballast & Load & 221 & 3.74 & 2.09 & 3.66 & 3.43\\
Laden & FO & 635 & 6.26 & 1.87 & 3.06 & 2.99\\
Laden & Load & 635 & 4.60 & 1.94 & 2.70 & 2.66\\\bottomrule
\end{tabular*}
\end{table}

\lead{Three-month outlook}
Across 54 common forecast origins, pooled slip MAE is 3.47 pp for persistence and 3.83 pp for trend. For laden slip the two errors are almost identical at 2.626 and 2.624 pp across 46 origins. Laden VOHI favours trend, with MAE falling from 4.04 to 2.14 points across 45 origins. Laden fuel MAE falls from 2.62 to 2.30 t/24\,h across 47 origins. Only three comparable origins support the ballast health comparison. The historical projection made in August 2020 for November placed the laden fuel deviation at $+2.53$ t/24\,h, with an empirical range of $[-2.59,7.65]$. That range spans both improvement and deterioration.

Weather screening changes the forecast comparison. After refitting the reference at Beaufort 5 or below, only 30 common three-month origins remain for laden VOHI. Persistence then gives 2.21 points MAE against 2.39 for trend, reversing the full-sample ranking. For laden fuel, trend still gives the lower error, 1.86 against 2.31 t/24\,h across 35 origins. No common ballast health origins remain. A fleet manager should see the number of comparable forecasts alongside the error for each loading condition.

\lead{Voyage comparisons}
Using only completed earlier legs, a route-specific mean gives fuel MAE of 3.40 t/24\,h for 44 legs. Five nearest earlier legs selected by mean RPM, draft and wind give 1.60 t/24\,h for 179 legs. The two populations differ and the latter method uses realised voyage averages. A pre-departure test would require planned engine settings, loading and forecast weather.

\section{Discussion}\label{sec:discussion}
\lead{From a daily report to an engineering decision}
The first question is whether the report represents a comparable operating point. Figure~\ref{fig:workflow} outlines the proposed workflow. When the main engine is off in port, the engineer reviews auxiliary operation separately. An unsupported comparison is withheld. When no supported log pair is available, the state estimate carries forward with growing uncertainty. For a supported report, the engineer sees the actual and expected values, their recent history and the applicable coverage alongside the score.

\plotfig{.94}{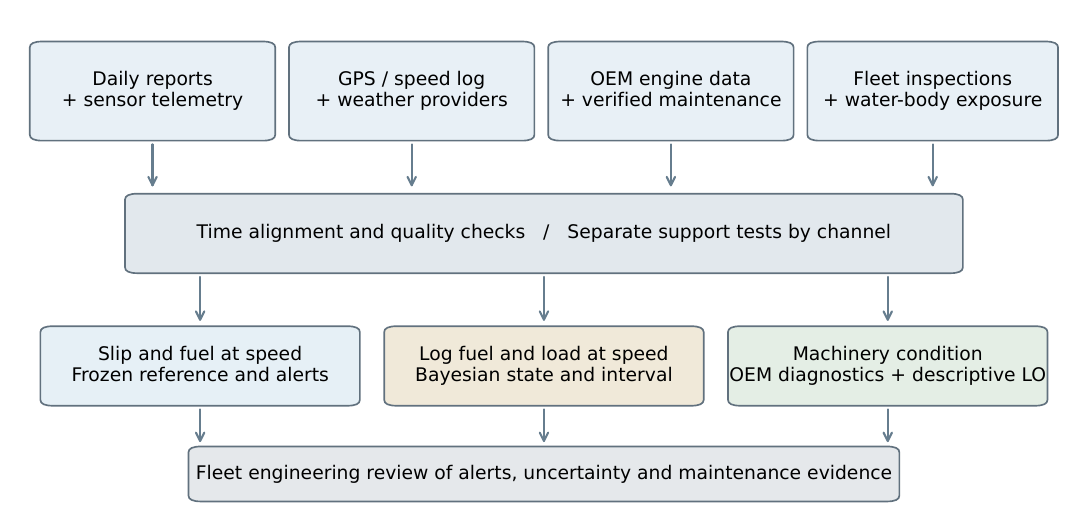}{Proposed daily review process. Only daily reports were used in this study. The frozen alert rule and Bayesian estimate enter review separately. GPS denotes the Global Positioning System and OEM denotes original equipment manufacturer.}{workflow}

For each loading mode and engine-on segment, the replay takes daily medians of jointly supported slip and fuel observations. A persistent review requires a current $z\geq2$ and at least three values at or above two for the same metric among the last five supported dates within 14 days, including today. Otherwise a current $z\geq3$ prompts a single-day review. These exploratory rules use information through that date. Dates and segment boundaries were reconstructed retrospectively.

Of 1,475 daily records grouped by segment and loading mode, 660 were unsupported, 802 produced no trigger, three prompted a single-day review and ten indicated persistent departures across two laden segments. This differs from the 904 Bayesian update days because the state model requires supported log fuel and load, whereas the alert uses slip and fuel.

Of 576 ballast records, 382 lacked joint support and another 50 had fewer than three supported dates in the window. The corresponding counts are 278 and 81 of 899 laden records. Thus only 144 ballast and 540 laden records could meet the persistence rule. A quiet period with sparse coverage gives little assurance of normal performance.

The Bayesian estimate provides context for the engineer. The trigger uses only the frozen $z$-scores. The engineer can compare the current departure with the longer-term state and its uncertainty before checking the underlying channels. For both persistent examples in Table~\ref{tab:replay}, the combined hydrodynamic interval still includes zero. Neither alert establishes a hull defect.

\begin{table}[!htbp]\centering\small
\caption{First persistent fuel and slip reviews and first unsupported report day in the holdout. Report values are medians by day, segment and mode. State estimates are daily posterior means with conditional 90\% intervals in log units. A dash means that the comparison was withheld.}\label{tab:replay}
\footnotesize\begin{tabular*}{.96\linewidth}{@{\extracolsep{\fill}}lrrr}\toprule
 & 27 Oct 2017 & 23 May 2018 & 24 Jun 2013\\\midrule
Mode & Laden & Laden & Ballast\\
STW actual / expected (kn) & 12.01 / 12.25 & 9.52 / 11.75 & --\\
Corrected slip actual / expected (\%) & 21.34 / 18.91 & 32.49 / 16.95 & --\\
FO actual / expected (t/24 h) & 54.00 / 45.75 & 43.83 / 45.85 & --\\
Slip / fuel robust $z$ & 0.09 / 4.12 & 2.56 / $-$0.99 & --\\

$d_h+d_p$ & $0.032\ [-0.009,0.073]$ & $0.023\ [-0.012,0.057]$ & --\\
$d_e$ & $-0.006\ [-0.038,0.025]$ & $-0.044\ [-0.072,-0.016]$ & --\\
VOHI & 68.30 & 77.66 & --\\
Review status & Persistent FO & Persistent slip & Unsupported\\\bottomrule
\end{tabular*}
\end{table}

The cases in Table~\ref{tab:replay} call for different checks. On 27 October 2017 fuel was 8.25 t/24\,h above expectation while speed was only 0.24 kn below expectation. The first checks are the fuel reporting interval, flow measurement, fuel properties and engine settings. On 23 May 2018 speed was 2.23 kn below expectation and slip was 15.54 pp high, yet fuel was 2.02 t/24\,h below its speed-conditioned prediction. The engineer would first verify current, speed log, RPM and sea state. A persistent deficit after those checks warrants inspection of the hull and propeller.

\lead{Hull fouling}
All fleet engineers consulted for this study agreed that predicting hull fouling is a critical prognostic objective \citep{sme_discussions}. As discussed above, daily vessel reports alone cannot isolate hull fouling as the root cause of performance degradation. Biofouling depends on exposure and maintenance. Coating condition, time spent idle, temperature, salinity, season and local organisms influence settlement \citep{imo2023,chan2022}. Fleet inspections linked to time spent in each water body and verified cleaning dates could inform a hull-specific prior. The present dataset cannot test that proposal.

\lead{Additional evidence and validation}
Table~\ref{tab:fields} prioritises information that would distinguish competing explanations for an alert. A retrospective maintenance screen compared the 90 days before and after port intervals within each mode, requiring ten supported reports on each side. A ten-point change in median VOHI was the review threshold. Of 192 port intervals, only ten had sufficient health scores on both sides in both modes. Three intervals warranted review in a single mode. None met the criterion for a change in both modes. Without dated work orders, the data cannot establish whether a change followed cleaning, propeller polishing or machinery work. They also cannot estimate the false-alarm rate against verified faults or establish remaining useful life.

Consistent with the distinction between primary and alternative measurements in ISO~19030 \citep{iso19030b,iso19030c}, independent water speed, calibrated shaft power and fuel mass flow would strengthen the two comparisons in Equation~\eqref{eq:rank}. With known fuel properties and stable transmission efficiency they separate engine conversion loss from combined hydrodynamic loss. The hull and propeller still share a null direction. Online separation requires another calibrated response whose sensitivities to $d_h$ and $d_p$ differ. Direct thrust measurement with wake measurements and propeller characteristics could supply such a response if those sensitivities are verified. Underwater inspections and separate interventions provide offline attribution and validation.

Where available, time-stamped Automatic Identification System (AIS) positions and speeds over ground could identify waiting followed by a faster run within the reporting interval. Aligning this track with engine hours would help select comparable passages. AIS alone supplies neither independent water speed nor shaft power.

\begin{table}[!htbp]\centering\small
\caption{Recommended additions to the dataset, grouped by the engineering question they address.}\label{tab:fields}
\begin{tabularx}{\linewidth}{@{}>{\raggedright\arraybackslash}p{.235\linewidth}Y Y@{}}\toprule
Question & Record and timing & Use in review\\\midrule
Was speed measured reliably? & Time-aligned speed log, satellite track, heading, current and wave observations during steady operation & Check distance, drift and the environmental correction independently.\\
Did power demand rise? & Calibrated shaft torque and RPM, delivered power, draft, trim and displacement for each interval & Compare power at matched water speed and loading.\\
Did engine conversion change? & Fuel mass flow, grade, heating value, engine setting and meter calibration & Compare fuel energy with measured work over the same period.\\
What changed underwater? & Dated hull and propeller inspections, coating history, idle locations and work orders & Validate loss attribution and compare periods before and after intervention.\\
Was oil use unusual? & Engine hours, generator load, oil additions, transfers and sampling records & Reconcile consumption with actual exposure and machinery condition.\\\bottomrule
\end{tabularx}\end{table}

\section{Conclusion}
This study investigated the extent to which routine
daily vessel reports can support quantitative
assessment of vessel performance and the inference
of underlying physical degradation mechanisms.
A physics-informed framework combining propulsion
kinematics, energy balance, loading-conditioned
statistical models and sequential Bayesian estimation
was developed and evaluated using nearly a decade
of operational data from a Capesize bulk carrier.

\textbf{A principal finding of this study is that
the availability of an extensive history of daily
operational reports does not, by itself, guarantee
complete observability of vessel condition.}

The structural analysis presented in
Section~\ref{sec:ident} establishes that, even
under the assumption of calibrated fuel-flow
and delivered-power measurements, independent
estimation of hull resistance and propulsive
efficiency degradation remains fundamentally
constrained by the measurement relationships.

Physics-informed modelling improves the
interpretability of available measurements by
establishing physically meaningful degradation
states, identifying measurement dependencies
and determining the combinations of degradation
mechanisms that can be inferred. Additional
measurements with sufficiently distinct and
calibrated physical sensitivities are required
to resolve the remaining structural ambiguities.

\textbf{The distinction between measurement
quantity and independent information content
is therefore central to vessel performance
monitoring.}

The longitudinal analysis demonstrates the
importance of explicitly accounting for vessel
loading. At comparable rotational speed, laden
operation exhibits a speed deficit of 0.99 kn
and an increase in corrected slip of 7.75
percentage points. At comparable water-relative
speed, the corresponding fuel consumption
increment is 1.79 tonnes per day.

Comparing the last two 12-month periods, the partially pooled model gives a mean increase of 4.02 tonnes per day in laden fuel deviation at comparable water speed and a median increase of 1.87. Excluding the last quarter of 2019 reduces the mean increase to 1.15. The mean slip deviation falls by 1.63 percentage points, with an interval spanning zero. These contrasting indicators warrant investigation of the passages concerned before attributing a change to vessel condition.

The sequential Bayesian formulation provides
a mechanism for incorporating each additional
daily report into the evolving estimate of vessel
condition. The conditional standard deviation
of the combined hydrodynamic degradation state
decreases from 0.1415 before the first update
to 0.0261 at the final supported observation,
representing an approximately 82\% reduction
in model-conditional uncertainty.

However, successive observations cannot resolve
structural ambiguities associated with unobservable
state combinations. Furthermore, the forecasting
assessment demonstrates that improved state
estimation precision does not necessarily translate
into improved short-term predictive accuracy.
Recent same-loading persistence gives the lowest error in all four daily comparisons. For ballast fuel, even a zero deviation gives a smaller error than the shared Bayesian estimate. The posterior is most useful here for expressing uncertainty about the inferred state, subject to the assumed relation between indicated load and power.

From a fleet management perspective, the proposed
framework enables each incoming daily report
to be evaluated against comparable historical
operating conditions, providing an assessment
of performance departures, their persistence,
associated uncertainty and potential engineering
implications. This capability supports targeted
investigation and maintenance planning while
retaining engineering oversight of diagnostic
and operational decisions.

An additional implication of the observability
analysis is its application to the design of
future vessel monitoring systems. The selection
of additional instrumentation should consider
the independent information contributed by each
measurement and its sensitivity to the physical
mechanisms of interest. Calibrated shaft torque
and power, independent water-relative speed,
fuel mass flow, environmental measurements and
verified hull and propeller inspection records
are particularly valuable in this regard.

The proposed framework also provides a basis
for integration with higher-frequency vessel
telemetry \citep{bsm}, independent weather services and
engine-manufacturer diagnostic platforms such
as Everllence CEON and PrimeServ Assist
\citep{everllenceassist}.
The integration of fleet-wide operating histories,
biofouling exposure and verified maintenance
events offers further opportunities to improve
diagnostic discrimination and prognostic
capability.

\textit{Ultimately, the effectiveness of vessel
performance monitoring depends on the ability
to translate available operational measurements
into physically interpretable, observable and
uncertainty-qualified estimates of vessel condition.
The framework developed in this study establishes
a foundation for extracting such information from
existing daily reporting systems and systematically
identifying the additional information required
for improved vessel health assessment.}

\section*{Acknowledgements}
This work grew from many discussions with our friend and colleague, the late Mr Shailesh Jha. Shailesh brought vision and a relentless drive to explore modern tools for improving merchant fleet operations. We also thank Mr P.~J.~Govind, Chief Engineer, Eastern Pacific Shipping, Mr V.~B.~Katti, Technical Manager, International Seaways, and Mr Atul Sethi, CEO, BAPMS/AAA Brazil, for their advice and for keeping the study relevant to evolving commercial maritime practices. 

\section*{Data and code availability}
The dataset contains private operational records and is unavailable for public release. The analytical scripts use derived report data and may be subject to the same restrictions.

\section*{Disclosure statement}
The authors report no potential conflict of interest.

\section*{Declaration of generative AI use}
The authors used OpenAI ChatGPT - Astra 6.3 to assist with analytical code, figure preparation, and manuscript drafting and editing.

\begingroup\setlength{\bibsep}{4pt}
\bibliography{references}
\endgroup
\FloatBarrier

\clearpage
\appendix
\section*{Appendix}
\renewcommand{\thesection}{A\arabic{section}}
\section{Descriptive assessment of machinery lubrication}
\label{app:lo}\begingroup\small
Lubricating oil use can reflect engine load, lubricator settings, running hours, replenishment practices and component condition. No oil channel enters the speed, slip, fuel, operational health or Bayesian models. Figure~\ref{fig:lo} summarises daily and voyage records at their respective reporting intervals.

\plotfig{.80}{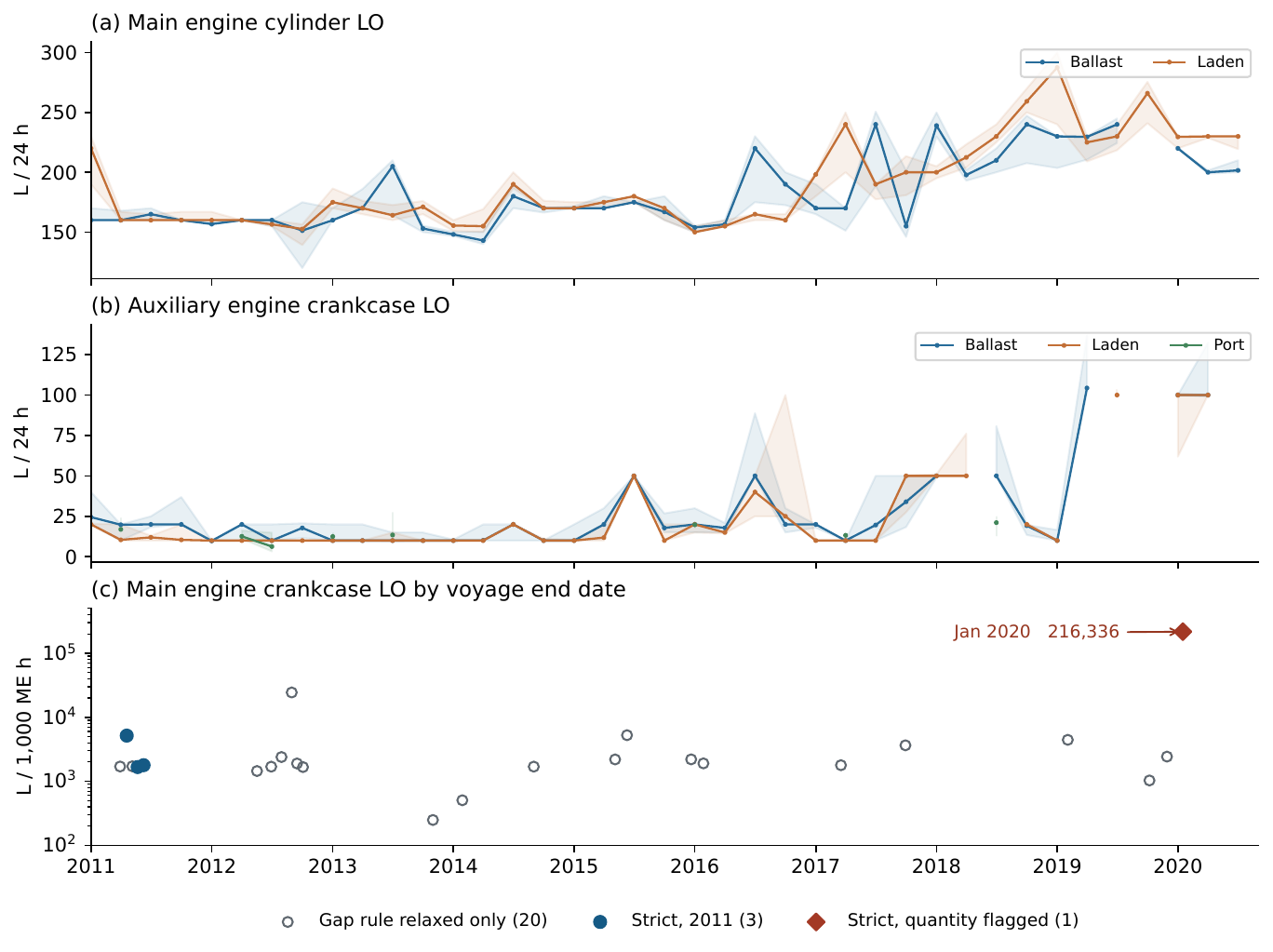}{Machinery oil use over time. The upper panels show medians and interquartile ranges for quarters with at least five positive observations per mode. The lower panel shows main-engine crankcase oil per 1,000 running hours on a logarithmic scale. The diamond flags the fourth strictly timed entry for verification. The open circles show only the 20 additional cases admitted by relaxing the gap rule.}{lo}

\lead{Daily quantities}The oil assessment starts from all 2,833 reports. Zero RPM and zero hours define the port group first. Among remaining reports with positive hours, the same draft limits define ballast and laden. Fifteen reports remain unclassified. The cylinder comparison uses the two sailing groups only.
Positive ME cylinder oil medians are 170 L/24\,h in ballast and 180 L/24\,h when laden, with three and five zero entries, respectively. The auxiliary engines continue running in port while the main engine is off. Positive AE crankcase medians are 19.2, 10.0 and 13.38 L/24\,h in ballast, laden and port operation. The corresponding zero counts are 330 of 1,048, 451 of 1,388 and 252 of 382. The high fraction of port zeros makes comparisons sensitive to reporting practice. A zero entry cannot establish zero use.

\lead{Voyage quantities}
Each ME crankcase entry covers the preceding continuous operating period between engine-off intervals, inferred from zero RPM and zero running hours. For segment $\ell$ with total oil $Q_{\ell}$ in litres and logged running hours $T_{\ell}$, the rate is $1000Q_{\ell}/T_{\ell}$ L per 1,000 h, excluding port hours. Each quantity is counted once.

Strict attribution requires off intervals on both sides of a segment with at least two records, each with 0--26 logged hours, a positive total and no positive RPM with zero hours. Successive dates within the segment must be at most two days apart. We require exactly one positive quantity on the final running record or in the following off interval, none in the interior and none on the first running record after that interval. A first running entry is never assigned to its own voyage. Dropping only the calendar-gap test admits 24 segments, including the four strict cases.

Of 192 operating segments, the four strict cases end on 19 April, 22 May and 9 June 2011 and 16 January 2020 in the analysis chronology. The last case records 32,666.7 L over 151 h, or 216,336 L per 1,000 h. The source entry bears the preceding date, 15 January. The quantity is present in both records but its units and allocation remain unverified. We retain it visibly flagged in Figure~\ref{fig:lo}(c). Passing the timing checks alone gives no assurance that the quantity is credible. Transfers, running hours and oil tests require verification before inferring wear. No predictive oil model was fitted.

\endgroup\FloatBarrier
\clearpage
\section{Sensitivity and calibration checks}\label{app:checks}
\lead{Rolling comparisons}
Of 63 and 103 eligible ballast reports in the two windows, 38 and 62 support FO and 38 and 57 support slip. The two laden windows contain 144 and 130 eligible reports. Support is target-specific and identical across the two models in Table~\ref{tab:windows}.

\begin{table}[!htbp]\centering\small
\caption{Change from the earlier to the later 12-month window. Counts give supported reports/segments. FO is evaluated at estimated STW (t/24\,h) and slip at RPM (pp). Brackets give conditional 90\% segment-bootstrap intervals.}\label{tab:windows}
\footnotesize\setlength{\tabcolsep}{3pt}
\begin{tabular*}{\linewidth}{@{\extracolsep{\fill}}llcrrrr@{}}\toprule
Mode & Target & Fit & Earlier & Later & Mean change & Median change\\\midrule
Ballast & FO & Partial & 38/6 & 62/8 & $-0.92\ [-3.08,+0.67]$ & $-0.65\ [-1.64,+1.13]$\\
 &  & Boosted & 38/6 & 62/8 & $-0.42\ [-2.86,+1.34]$ & $+0.18\ [-0.80,+1.37]$\\
 & Slip & Partial & 38/6 & 57/8 & $-5.03\ [-7.57,-2.43]$ & $-5.92\ [-8.11,-2.02]$\\
 &  & Boosted & 38/6 & 57/8 & $-7.79\ [-13.27,-0.55]$ & $-7.96\ [-15.60,+1.37]$\\
\midrule
Laden & FO & Partial & 87/4 & 111/5 & $+4.02\ [+1.17,+7.61]$ & $+1.87\ [+0.79,+11.03]$\\
 &  & Boosted & 87/4 & 111/5 & $+4.04\ [+1.38,+7.25]$ & $+2.33\ [+1.28,+11.38]$\\
 & Slip & Partial & 89/4 & 79/4 & $-1.63\ [-4.67,+1.25]$ & $-1.25\ [-3.57,+0.94]$\\
 &  & Boosted & 89/4 & 79/4 & $-2.18\ [-6.71,+0.79]$ & $-2.27\ [-5.64,+1.00]$\\\bottomrule
\end{tabular*}\end{table}

In forward calibration, median FO error and robust scale for the boosted fits were $-0.18$ and 1.51 t/24\,h in ballast and $-0.31$ and 1.23 when laden. For slip they were 1.26 and 5.97 pp in ballast and 0.75 and 6.08 pp when laden. The respective calibration counts were 195 and 232 by mode for each target. The partially pooled fits used 210 and 222. Changes above use unstandardised errors, so a constant centre cancels within mode.

\lead{Load as a power proxy}
The two rows of Equation~\eqref{eq:rank} imply that a change in the power proxy also changes the engine estimate obtained by subtraction. For example, if the true multiplier were $\beta_L$ and the analysis used one, the fuel--load difference would include $(1-1/\beta_L)(d_h+d_p)$ in addition to $d_e$.

\begin{table}[!htbp]\centering\small
\caption{Final estimates and conditional 90\% intervals in log units using the historical reference and equal priors. Daily estimates use covariance multiplier four. The monthly result includes the partial month of August 2020.}\label{tab:beta}
\begin{tabular*}{.95\linewidth}{@{\extracolsep{\fill}}lcrr@{}}\toprule
Update & $\beta_L$ & $d_h+d_p$ & $d_e$\\\midrule
Daily & 0.7 & $0.0276\ [-0.0072,0.0623]$ & $-0.0226\ [-0.0550,0.0098]$\\
 & 1.0 & $0.0407\ [-0.0022,0.0835]$ & $-0.0360\ [-0.0670,-0.0051]$\\
 & 1.3 & $0.0515\ [0.0031,0.0999]$ & $-0.0484\ [-0.0796,-0.0171]$\\\midrule
Monthly & 0.7 & $0.0272\ [-0.0210,0.0754]$ & $-0.0190\ [-0.0655,0.0274]$\\
 & 1.0 & $0.0379\ [-0.0224,0.0983]$ & $-0.0296\ [-0.0737,0.0146]$\\
 & 1.3 & $0.0478\ [-0.0215,0.1172]$ & $-0.0400\ [-0.0847,0.0048]$\\\bottomrule
\end{tabular*}\end{table}

\begin{table}[!htbp]\centering\small
\caption{Synthetic coverage. Entries count final nominal 90\% intervals containing the fixed truth out of 150 sequences per row. Unless indicated, $\beta_L=1$ and prior standard deviations are equal. The equal-sensitivity speed row uses $b_c=3,4$ for ballast and laden with $\gamma_c=1$ for both.}\label{tab:synthetic}
\begin{tabular*}{.95\linewidth}{@{\extracolsep{\fill}}llrrr@{}}\toprule
Observation & Scenario & $d_h$ & $d_p$ & $d_e$\\\midrule
$A_2$ & Equal prior & 150 & 150 & 135\\
$A_2$ & Hull prior & 148 & 150 & 133\\
$A_2$ & Propeller prior & 0 & 1 & 136\\
$A_2$ & $\beta_L=0.7$ & 150 & 150 & 132\\
$A_2$ & $\beta_L=1.3$ & 150 & 150 & 136\\
$A_c$ & Equal speed sensitivities & 150 & 150 & 133\\
$A_c$ & Speed A & 147 & 148 & 137\\
$A_c$ & Speed B & 148 & 149 & 134\\
$A_c$ & Speed A, repeat & 145 & 146 & 133\\\bottomrule
\end{tabular*}\end{table}
\FloatBarrier

\end{document}